\documentclass[amsmath,amssymb,aps,nature,twocolumn,floatfix]{revtex4-2}

\usepackage{graphicx}
\usepackage{dcolumn}
\usepackage{bm}
\usepackage{subcaption}
\usepackage[justification=Justified]{caption}
\usepackage{comment}
\usepackage{xcolor}
\usepackage{siunitx}
\usepackage{amsmath,amssymb}
\renewcommand{\selectlanguage}[1]{}
\usepackage[final,
	pdftex,
	colorlinks=true,
  	urlcolor=blue,
  	linkcolor=blue,
  	citecolor=blue
]{hyperref}

\usepackage{silence}
\newcommand{\abs}[1]{\ensuremath{\left\vert{#1}\right\vert}}

\newcommand{\ket}[1]{\ensuremath{\left\vert{#1}\right\rangle}}

\begin{document}

\title{
\color{black}Super- to Subradiance - Catch and Release in a Programmable Atomic Array}

\author{Alec Douglas}
\thanks{These authors contributed equally to this work}
\author{Michal Szurek}
\thanks{These authors contributed equally to this work}
\author{Rui Jiang}
\author{Avishi Poddar}
\author{Oriol Rubies-Bigorda}
\author{Yidan Wang}
\author{Susanne F. Yelin}
\author{Sandra Brandstetter}
\author{Markus Greiner}
\affiliation{Department of Physics, Harvard University, Cambridge, MA 02138, USA}
\thanks{amdouglas@g.harvard.edu,\\ mgreiner@g.harvard.edu}

\date{\today}

\begin{abstract}
Independent atoms radiate isotropically at a fixed intrinsic rate. Making that emission faster, slower, or directional has long meant reshaping the surrounding electromagnetic environment with mirrors, cavities, or nanophotonic waveguides. Ordered subwavelength atomic arrays flip this paradigm: instead of using static photonic hardware, the atoms themselves act as a programmable optical medium. Within this medium, collective interference splits excitations into bright superradiant modes that couple strongly and directionally to light, and dark subradiant modes protected from decay~\cite{shahmoon_cooperative_2017, asenjo-garcia_exponential_2017, rubies-bigorda_photon_2022, ruostekoski_cooperative_2023}. However, reciprocity forbids directly exciting modes that do not radiate into the far field, making deterministic access to subradiant states a long-standing challenge in quantum optics~\cite{dicke_coherence_1954, facchinetti_storing_2016, jen_phase-imprinted_2017, ballantine_subradiance-protected_2020, ballantine_quantum_2021, rubies-bigorda_photon_2022, ferioli_storage_2021, douglas_many-body_2026}. Here we harness both regimes on a single transition in a two-dimensional array, demonstrating deterministic subradiant optical storage and on-demand release alongside directional coupling to a single optical mode. Imprinting a programmable spatial phase pattern from the far field coherently switches the array between constructive and destructive interference, varying both the radiative decay rate and optical coherence lifetime nearly 100-fold. In the superradiant regime, the array acts as an atomic phased-array antenna, coupling emission with 41\% efficiency into a single-mode fiber, matching aperture-limited theory, over 50 reload-free cycles. These results establish programmable subwavelength arrays as cavity-free interfaces for free-space quantum optics, optical memories, and quantum networks.
\end{abstract}

\maketitle

\begin{figure}[!t]
    \centering
    \includegraphics[width=\columnwidth]{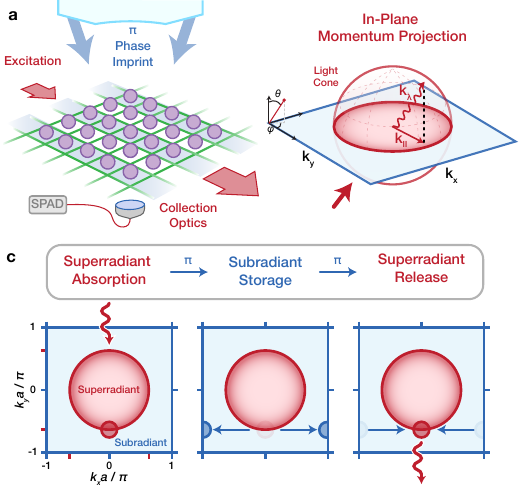}
    \caption{%
    \textbf{Catching, storing, and releasing light in a subwavelength atomic array.}
    \textbf{a.} Collective interference turns a subwavelength atomic monolayer into a cavity-free optical medium, realized here with a two-dimensional $^{168}\mathrm{Er}$ array ($a = 266\,\mathrm{nm} < \lambda/2$ for the $\lambda = 841\,\mathrm{nm}$ transition). Reshaping the spatial phase across the array dynamically controls its radiative coupling, implemented by exciting the monolayer with an in-plane drive and projecting a $488\,\mathrm{nm}$ optical superlattice to imprint a staggered $\pi$ phase shift on alternating rows. The array can also channel directional superradiant emission into an optical fiber feeding a single-photon avalanche diode (SPAD), with photons collected by an in-vacuum lens.
    \textbf{b.} Collective emission is governed by in-plane momentum conservation. Free-space photons carry wavevectors on a sphere of radius $k_\lambda = 2\pi/\lambda$, whose projection onto the atomic plane defines the light cone (red disk). Spin waves inside this cone couple strongly to propagating light, whereas higher-momentum states outside it couple only to evanescent fields, shielding them from radiative decay and forbidding direct optical excitation by reciprocity.
    \textbf{c.} Catch-and-release protocol across the light-cone boundary. An absorbed in-plane photon prepares a bright superradiant spin wave at the light-cone edge (left). A $\pi/a$ momentum kick from the $488\,\mathrm{nm}$ superlattice transfers the excitation to the Brillouin-zone edge ($k_x = \pm\pi/a$) for subradiant storage (middle). A second kick restores the original wavevector, releasing the stored excitation on demand as a directional superradiant pulse (right).
    }
    \label{fig:setup}
\end{figure}

Controlling how light and matter interact lies at the heart of quantum technologies ranging from quantum networks and optical memories to precision clocks~\cite{kimble_quantum_2008, hammerer_quantum_2010, chang_quantum_2014, ludlow_optical_2015}. These platforms require both channeling photons efficiently into a chosen optical mode and shielding atomic excitations from radiative decay. Conventional interfaces address these tasks separately, placing emitters inside optical resonators or nanophotonic structures that fix the spatial mode and emission rate in hardware~\cite{reiserer_cavity-based_2015, chang_colloquium_2018}, while shelving excitations in auxiliary internal states whenever radiative decay must be suppressed~\cite{fleischhauer_dark-state_2000, gorshkov_universal_2007}. Collective atomic ensembles offer a fundamentally different approach by building the optical interface out of the quantum emitters themselves~\cite{jenkins_controlled_2012, bettles_enhanced_2016, shahmoon_cooperative_2017, ruostekoski_cooperative_2023}. When atoms are closely spaced, optical emission becomes a collective property tuned by the system's many-body state~\cite{dicke_coherence_1954,skribanowitz_observation_1973,gross_superradiance_1982,pavolini_experimental_1985,devoe_observation_1996,guerin_subradiance_2016,masson_universality_2022}. This opens the possibility of dynamically controlling how atoms couple to light, or decouple from it altogether, simply by reshaping their collective state rather than modifying external hardware.

In a subwavelength two-dimensional array, these collective excitations separate cleanly into bright superradiant and dark subradiant states, distinguished by their momenta~\cite{shahmoon_cooperative_2017, asenjo-garcia_exponential_2017, rubies-bigorda_photon_2022, ruostekoski_cooperative_2023}. Propagating free-space light carries a fixed momentum of magnitude $k_\lambda$ set by its wavelength $\lambda$, limiting the in-plane momentum a photon can impart to or carry away from the array. Collective excitations whose momentum matches an incoming or outgoing photon's in-plane momentum are superradiant, readily absorbing incident beams and radiating them back as a fast, directed pulse~\cite{scully_directed_2006, shahmoon_cooperative_2017, rui_subradiant_2020, solomons_universal_2024}. If the atoms sit sufficiently close together ($a < \lambda/\sqrt{2}$ in a square lattice, where $a$ is the interatomic spacing), the lattice supports dark subradiant collective states with higher momentum than any free-space photon at $\lambda$ carries~\cite{porras_collective_2008, asenjo-garcia_exponential_2017, ruostekoski_cooperative_2023}. Any excitation placed in these states cannot radiate in any direction due to momentum mismatch and remains trapped directly on the optical transition~\cite{asenjo-garcia_exponential_2017, zhang_subradiant_2020, rubies-bigorda_photon_2022}. Similarly, this mismatch prevents incoming light from exciting these subradiant states directly. Reliably accessing super- and subradiant states has long been proposed to enable cavity-free quantum memories~\cite{facchinetti_storing_2016, manzoni_optimization_2018, ballantine_quantum_2021}, low-loss dipolar photon--photon interactions~\cite{bekenstein_quantum_2020, moreno-cardoner_quantum_2021, rusconi_exploiting_2021, wang_multiexcitation_2026, wang_universal_2026}, and atomic clocks beyond single-atom radiative limits~\cite{ostermann_protected_2013, ostermann_protected_2014}.

Optical lattices and tweezer arrays have realized such collective states in free space, enabling steady-state collective spectroscopy~\cite{hutson_observation_2024, hofer_single-atom_2025} and subwavelength cooperative reflection~\cite{rui_subradiant_2020, srakaew_subwavelength_2023}. Recently, combining deeply subwavelength ($a < \lambda/2$, where higher-order Bragg diffraction disappears) atomic arrays with time-resolved, single-emitter microscopy opened experimental access to many-body radiative dynamics, directly resolving super- and subradiant decay, emergent spatial correlations, and the closure of diffraction channels~\cite{douglas_many-body_2026}. Across all of these arrays, however, subradiant states were either probed statically or populated only through spontaneous decay. Exploiting super- and subradiant states for an active optical interface requires deterministically switching between them while channeling emission into a single optical mode. Both tasks are governed by the spatial phases across the ensemble, which set the momentum of the collective excitation and the wavefront of the emitted light. Engineering optical phases in disordered atomic ensembles has populated subradiant states and modulated directional superradiant emission~\cite{he_geometric_2020, ferioli_storage_2021,ji_superradiant_2023}. Yet without ordered positions, imprinted phase patterns do not map onto collective eigenstates, scattering light into many modes and mixing super- and subradiant states that rapidly dephase. Clean phase switching between discrete bright and dark states has instead been realized in few-body systems of waveguide-coupled superconducting circuits at microwave wavelengths~\cite{wang_controllable_2020, zanner_coherent_2022, kannan_-demand_2023, du_programmable_2026}. Subwavelength arrays introduce a new paradigm with both well-structured states and the prospect for clean phase control over hundreds to thousands of ideal optical emitters.

Here we realize such a programmable optical interface in a two-dimensional subwavelength $^{168}\mathrm{Er}$ array ($a/\lambda = 0.316$), uniting deterministic preparation of a coherent dark state with efficient single-mode extraction. After exciting a superradiant state that radiates nearly tenfold faster than an isolated atom, we coherently populate a subradiant state by pulsing on a shorter-wavelength optical superlattice of period $2a$ aligned to the array to imprint a $\pi$ phase shift on every other row~\cite{rubies-bigorda_photon_2022}. This subwavelength phase pattern injects momentum, transferring the excitation into a dark state~\cite{jen_phase-imprinted_2017, ballantine_subradiance-protected_2020, ballantine_quantum_2021, rubies-bigorda_photon_2022}. We verify this transfer and the preserved spatial coherence with single-site microscopy of the subradiant state's alternating phase pattern~\cite{su_fast_2025, douglas_many-body_2026}. Destructive interference extends both radiative lifetime and optical coherence time almost a hundredfold over the bright mode, reaching nearly ten times their single-atom bounds. Applying a second $\pi$ phase imprint after a variable storage duration restores constructive interference, releasing the stored excitation on demand as a directional superradiant pulse. Furthermore, by driving the array in-plane to launch a single superradiant beam, we collect $70(3)\%$ of all emitted photons through one lens and couple $41(2)\%$ directly into a single-mode optical fiber, matching finite-aperture coupled-dipole theory. The trapped array sustains this fiber-coupled emission across 50 consecutive excitation--emission cycles without reloading. Together, these results establish ordered atomic arrays as programmable, cavity-free optical interfaces, opening a route to free-space quantum memories, interacting many-body quantum optics, and atomic clocks that surpass the radiative limit.

\begin{figure*}[t]
    \centering
    \includegraphics[width=0.96\textwidth]{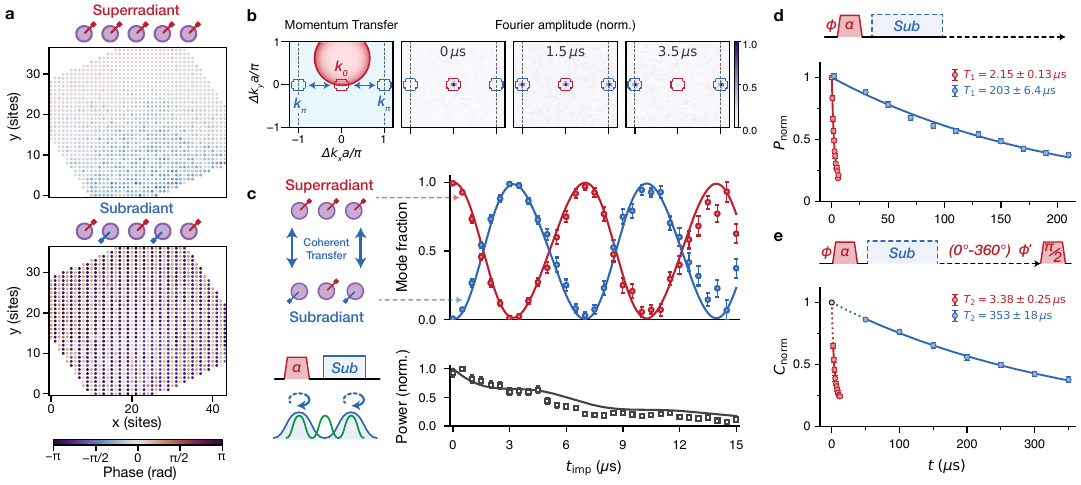}
    \caption{
    \textbf{Coherent switching into a long-lived subradiant spin wave.}
    \textbf{a.} The phase imprint transforms a uniform superradiant spin wave $\ket{\mathbf{k}_0}$ (top) into a staggered subradiant mode $\ket{\mathbf{k}_\pi }$ in which neighboring rows oscillate out of phase (bottom), directly visualized via site-resolved Ramsey phase tomography.
    \textbf{b.} In momentum space, this staggered phase shifts the collective excitation cleanly across the light-cone boundary (left). Normalized Fourier amplitudes of the reconstructed spin wave at superlattice pulse durations of $0$, $1.5$, and $3.5\,\mu\mathrm{s}$ track spectral weight moving from $\ket{\mathbf{k}_0}$ (red window) to the Brillouin-zone edge $\ket{\mathbf{k}_\pi }$ (blue window).
    \textbf{c.} Coherent, reversible transfer oscillates between the bright $\ket{\mathbf{k}_0}$ (red) and dark $\ket{\mathbf{k}_\pi }$ (blue) modes as a function of superlattice pulse duration $t_{\mathrm{imp}}$, plotted as the fraction of Fourier power in each window of \textbf{b}. The summed power normalized to its peak (bottom) tracks radiative decay during the finite-duration imprint. Points show measurements, solid curves show coupled-dipole simulations, and error bars denote bootstrap standard errors.
    \textbf{d.} Crossing the light-cone boundary suppresses radiative decay by nearly two orders of magnitude, extending the population lifetime from $T_1^0 = 2.15 \pm 0.13\,\mu\mathrm{s}$ in $|k_0\rangle$ (red) to $T_1^\pi = 203 \pm 6\,\mu\mathrm{s}$ in $|k_\pi\rangle$ (blue), tenfold longer than the single-atom lifetime $\tau = 20\,\mu\mathrm{s}$. Solid curves are exponential fits to the excited-state population $P_{\mathrm{norm}}$, normalized to its fitted $t = 0$ value.
    \textbf{e.} Destructive interference preserves spatial optical coherence across the array, extending the coherence time from $T_2^0 = 3.38 \pm 0.25\,\mu\mathrm{s}$ in $\ket{\mathbf{k}_0}$ (red) to $T_2^\pi = 353 \pm 18\,\mu\mathrm{s}$ in $\ket{\mathbf{k}_\pi }$ (blue), approaching the radiative bound $2T_1^\pi \simeq 406\,\mu\mathrm{s}$. Normalized coherence $C_{\mathrm{norm}}$ is extracted from the Ramsey fringe amplitude for $\ket{\mathbf{k}_0}$ and the background-subtracted shot-to-shot standard deviation for $\ket{\mathbf{k}_\pi }$, normalized to the $t = 0$ extrapolations (dotted curves) of the exponential fits (solid curves). Error bars in \textbf{d} (\textbf{e}) show one standard error in the normalized population (coherence).
    }
    \label{fig:coherent_transfer}
\end{figure*}

\section{Coherent access to dark spin waves}
\label{sec:light-cone}

We prepare a two-dimensional Mott insulator of $N = 700$ to $1{,}800$ ultracold $^{168}\mathrm{Er}$ atoms at $>93\%$ filling in a square optical lattice of spacing $a = 266\,\mathrm{nm}$ (Fig.~\ref{fig:setup}a). The monolayer occupies a single plane of a vertical optical lattice at  $515\,\mathrm{nm}$ spacing, with the atoms cooled to their three-dimensional vibrational ground state. We address the atoms on erbium's narrow, closed optical transition at $\lambda = 841\,\mathrm{nm}$ with linewidth $\Gamma/2\pi = 8\,\mathrm{kHz}$, corresponding to a single-atom lifetime $\tau = 20\,\mu\mathrm{s}$. Because the lattice spacing is well below half the transition wavelength ($a/\lambda = 0.316$), the array operates deep in the subwavelength regime, where light scattered by neighboring atoms interferes coherently to form collective radiative modes without losing photons to higher-order diffraction.

We probe this subwavelength array using single-site, state-selective atomic imaging, revealing the presence of an optical excitation at every lattice site~\cite{douglas_many-body_2026, su_fast_2025}. Resolving individual atoms across the lattice reveals collective excitations even when they are radiatively dark, cleanly distinguishing trapped excitations from atom loss. After a variable evolution time, we apply a fast resonant blowout pulse on the broad $401\,\mathrm{nm}$ transition to expel ground-state atoms while leaving atoms in the $841\,\mathrm{nm}$ excited state behind. Once those excited atoms decay to the ground state, we expand the horizontal lattice spacing to $3\,\mu\mathrm{m}$ and image the surviving atoms with single-site resolution (Methods~\ref{subsec:Imaging}).

To create a collective optical excitation in the array, we illuminate the monolayer with a weak resonant $841\,\mathrm{nm}$ pulse incident at polar angle $\theta$ and azimuthal angle $\varphi$ (Fig.~\ref{fig:setup}a). In illustrated pulse sequences, we denote this weak excitation by $\alpha$, with $\alpha\ll\pi/2$ (Methods~\ref{subsubsec:linear}).Because the incoming wavefront drives all sites with its projected spatial phase gradient, the pulse prepares a bright spin wave $\ket{\mathbf{k}_0}$ carrying in-plane wavevector $\mathbf{k}_\parallel$ of magnitude $|\mathbf{k}_\parallel| = k_\lambda \sin\theta$, where $k_\lambda = 2\pi/\lambda$. Once the pulse ends, constructive interference among these dipoles causes the spin wave to radiate rapidly into phase-matched outgoing beams of the same $\varphi,\pm\theta$. Tracking the excited-state population after an in-plane pulse ($\theta \approx 90^\circ$) yields a superradiant lifetime of $T_1^0 = 2.15(13)\,\mu\mathrm{s}$, nearly ten times shorter than the $\tau = 20\,\mu\mathrm{s}$ single-atom lifetime~\cite{douglas_many-body_2026}.

Whether a collective spin wave radiates rapidly like this bright mode or remains dark is governed by the magnitude of its in-plane quasimomentum $\mathbf{k}_\parallel$ relative to the photon momentum $k_\lambda$ (Fig.~\ref{fig:setup}b). In an infinite periodic monolayer, single-excitation eigenstates are delocalized spin waves labeled by $\mathbf{k}_\parallel$. Conservation of in-plane momentum requires any emitted photon to carry $\mathbf{k}_\parallel$ up to a reciprocal lattice vector, fixing its out-of-plane wavevector component to
\begin{equation}
    k_{\perp} = \pm\sqrt{k_{\lambda}^2 - \lvert\mathbf{k}_{\parallel}\rvert^2}.
    \label{eq:light-cone}
\end{equation}
Spin waves with $|\mathbf{k}_\parallel| \le k_\lambda$ yield real $k_\perp$ and form a circular bright region in the Brillouin zone known as the free-space light cone, with our nearly in-plane excitation sitting right at its boundary $|\mathbf{k}_0| \approx k_\lambda$. Outside this light cone ($|\mathbf{k}_\parallel| > k_\lambda$), $k_\perp$ becomes imaginary, so the electromagnetic field turns purely evanescent and decouples from propagating photons~\cite{asenjo-garcia_exponential_2017, ruostekoski_cooperative_2023} (Methods~\ref{subsec:theory}). 
In an infinite, defect-free array of pinned atoms these states are completely dark.  In our finite array, edges, occasional vacancies, and atomic motion weakly mix dark and bright momenta (Methods~\ref{subsec:modeling}), yet the light-cone boundary still sharply divides the collective radiative spectrum~\cite{shahmoon_cooperative_2017, asenjo-garcia_exponential_2017, rui_subradiant_2020, ballantine_quantum_2021, rubies-bigorda_photon_2022}.

Because any propagating beam carries in-plane momentum $|\mathbf{k}_\parallel| = k_\lambda \sin\theta \le k_\lambda$, optical reciprocity forbids directly exciting subradiant modes outside the light cone from the far field. To cross this light-cone boundary dynamically, we catch the incoming pulse in the strongly coupled bright mode $\ket{\mathbf{k}_0}$ and rapidly alter the phases of the oscillating atomic dipoles before the excitation decays~\cite{facchinetti_storing_2016, ballantine_subradiance-protected_2020, ballantine_quantum_2021, rubies-bigorda_photon_2022, cech_dispersionless_2023}. Immediately after excitation, we project an off-resonant $488\,\mathrm{nm}$ optical superlattice of period $2a$ through the microscope objective along one lattice axis for a variable duration $t_{imp}$ (Fig.~\ref{fig:setup}a,c). Because the excited and ground states have different polarizabilities at $488\,\mathrm{nm}$ ($\alpha_e/\alpha_g \simeq 0.6$), this standing wave induces a differential light shift between adjacent atomic rows. Accumulating a relative phase of $\pi$ after an imprint duration of $t_{\pi}$ shifts the quasimomentum by $\Delta k = \pi/a$, jumping directly across the light-cone boundary from $\ket{\mathbf{k}_0}$ into a staggered subradiant mode $\ket{\mathbf{k}_\pi}$ near the Brillouin-zone edge without traversing intermediate bright states (Fig.~\ref{fig:setup}c, Methods~\ref{subsec:theory}) \cite{rubies-bigorda_photon_2022,ballantine_quantum_2021}. Applying a second identical pulse brings the accumulated phase between rows to $2\pi$, returning the excitation to $\ket{\mathbf{k}_0}$ up to a reciprocal lattice vector. Aligning the atomic rows to the intensity extrema of the superlattice eliminates first-order optical forces and suppresses motional excitation into higher vibrational bands during each brief phase imprint.

We directly visualize the coherent transfer between bright and dark spin waves using site-resolved Ramsey tomography (Fig.~\ref{fig:coherent_transfer}a). By scanning the phase of a second resonant pulse, we reconstruct the local optical quadratures across the array (Methods~\ref{subsec:phase_tomography}). The reconstructed phase maps reveal the initially smooth phase profile developing into a staggered pattern in which neighboring rows oscillate out of phase. In momentum space, Fourier weight oscillates between the initial bright mode $\ket{\mathbf{k}_0}$ and the targeted dark mode $\ket{\mathbf{k}_\pi}$ as the superlattice pulse duration increases, in close agreement with coupled-dipole simulations with no free parameters (Fig.~\ref{fig:coherent_transfer}b,c and Methods~\ref{subsec:modeling}). Note that all observations are in the frame of the incident excitation beam, moving $\ket{\mathbf{k}_0}$ to the center of the Fourier plane. These observations establish that the phase imprint coherently and reversibly transfers optical coherence into a prescribed subradiant spin wave, rather than merely populating a long-lived manifold of dark states. The oscillations retain nearly full contrast despite radiative losses during the finite-duration phase imprint.

\begin{figure}[h!]
    \centering
    \includegraphics[width=0.98\columnwidth]{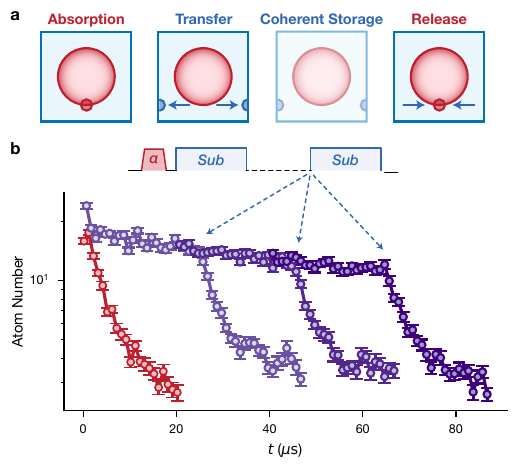}
    \caption{
    \textbf{On-demand storage and release of collective optical excitations.}
    \textbf{a.} Destructive interference traps a collective excitation directly on the optical transition without cavities or auxiliary shelving states. In momentum space, an absorbed in-plane pulse prepares a bright superradiant spin wave at the light-cone boundary, a $\pi$ phase imprint transfers it into a protected subradiant mode where it remains stored with the superlattice switched off, and a second identical imprint restores the original wavevector for superradiant release.
    \textbf{b.} Programmable dark holds retain over two-thirds of the caught excitation after $60\,\mu\mathrm{s}$, spanning three single-atom lifetimes, before a second phase imprint immediately restores fast superradiant decay on command. Excited-state atom number is shown versus time after excitation for continuous superradiant decay (red) and for storage intervals of $20$, $40$, and $60\,\mu\mathrm{s}$ (purple), with dashed arrows marking the release pulses. Lines connect data points as guides to the eye, and error bars show the standard error of the mean. 
    }
    \label{fig:catch_release}
\end{figure} 

Transferring the spin wave outside the light cone dramatically suppresses its radiative decay (Fig.~\ref{fig:coherent_transfer}d). Exponential fits to the excited-state population yield a subradiant lifetime of $T_1^\pi = 203(6)\,\mu\mathrm{s}$ for the staggered $\ket{\mathbf{k}_\pi}$ mode, compared with $T_1^0 = 2.15(13)\,\mu\mathrm{s}$ in the superradiant $\ket{\mathbf{k}_0}$ state. Spatial phase control on a single closed transition thus suppresses radiative decay by a factor of $94$~\cite{facchinetti_storing_2016, rubies-bigorda_photon_2022}, shifting collective emission from $9.3$ times faster than an isolated atom ($\tau = 20\,\mu\mathrm{s}$) to $10.2$ times slower. The finite lifetime of $\ket{\mathbf{k}_\pi}$ reflects the on-site atomic wavepacket spread~\cite{jenkins_controlled_2012,shahmoon_cooperative_2017,guimond_subradiant_2019,eltohfa_effects_2025}, array edges, and occasional vacancies, with the motional contribution reducible under deeper lattice confinement (Methods~\ref{subsec:modeling}).

\begin{figure*}[t]
    \centering
    \includegraphics[width=1.0\textwidth]{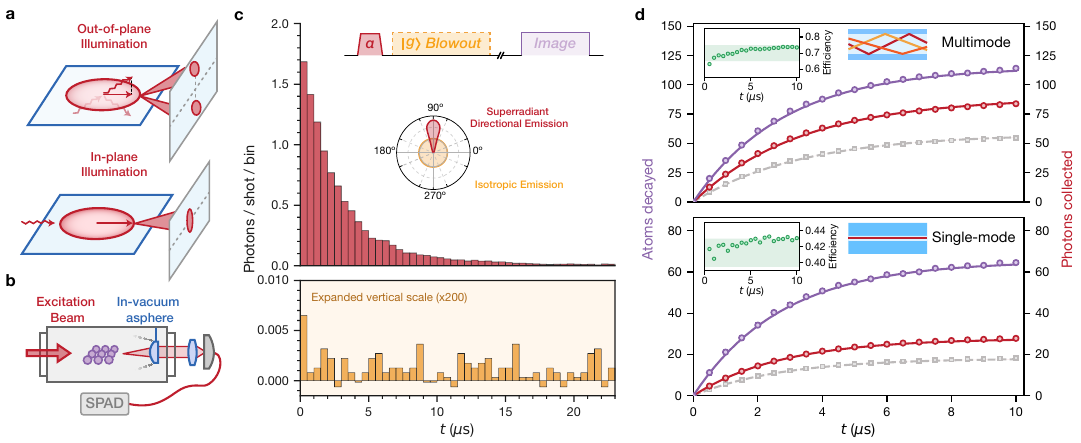}
    \caption{
    \textbf{Cavity-free directional coupling into a single optical mode.}
    \textbf{a.} Driving near the light-cone boundary ($|k_\parallel| \simeq k_\lambda$) merges the transmitted and reflected emission lobes of a subwavelength monolayer into a single forward beam propagating along the atomic plane, overcoming the $50\%$ single-beam limit of out-of-plane illumination while suppressing all higher diffraction orders.
    \textbf{b.} This edge-directed superradiant beam is captured along a separate in-plane excitation axis by a single in-vacuum aspheric lens ($\mathrm{NA} = 0.22$, covering $1.2\%$ of $4\pi$ solid angle) and coupled into an optical fiber feeding a single-photon avalanche diode (SPAD).
    \textbf{c.} Collective interference boosts the peak photon arrival rate in the fiber by more than $500$-fold, combining accelerated superradiant decay with directional focusing into the small collection solid angle. Dark-count-subtracted SPAD histograms compare coherent in-plane excitation (red, top) against an uncorrelated isotropic reference (orange, bottom, scaled $\times 200$) prepared by expelling ground-state atoms immediately after excitation, with the polar inset illustrating directional versus isotropic emission.
    \textbf{d.} Even without a cavity or mode-shaping optics, the bare monolayer channels $70 \pm 3\%$ of its total emission into a multimode fiber (top) and $41 \pm 2\%$ into a single-mode fiber (bottom), matching finite-aperture coupled-dipole predictions of $70\%$ and $41\%$ (insets). Cumulative collected photons (red) are compared against cumulative decayed excited atoms measured via microscopy (purple), with gray squares showing counts corrected only for detector efficiency before accounting for optical transmission; solid and dashed lines are guides to the eye. Green shaded bands in the insets indicate theoretical uncertainties dominated by collection geometry for multimode collection (top) and the fiber manufacturer's mode-field diameter tolerance for single-mode collection (bottom). Error bars on decayed data show standard error of the mean. 
    }
    \label{fig:directionality}
\end{figure*}

\section{Catching and releasing optical excitations}
\label{sec:storage}

A long population lifetime alone does not guarantee that a stored excitation can be retrieved: inhomogeneous light shifts or atomic motion could still scramble the phases across the array, leaving the excitation trapped in a mixture of dark modes. Releasing the light on command requires preserving the staggered spatial phase of $\ket{\mathbf{k}_\pi}$ while the excitation is stored in the array. We track this phase directly using site-resolved Ramsey tomography after variable dark hold times (Fig.~\ref{fig:coherent_transfer}e and Methods~VD). Because all sites are imaged together in each shot, we extract spatial phase correlations across the array without sensitivity to shot-to-shot laser phase drift. Crossing the light-cone boundary extends the optical coherence time by two orders of magnitude, from $T_2^0 = 3.38(25)\,\mu\mathrm{s}$ in $\ket{\mathbf{k}_0}$ to $T_2^\pi = 353(18)\,\mu\mathrm{s}$ in $\ket{\mathbf{k}_\pi}$. This coherence lasts nearly nine times longer than the single-atom limit ($2\tau = 40\,\mu\mathrm{s}$) and approaches the radiative bound $2T_1^\pi \simeq 406\,\mu\mathrm{s}$, showing that the dark state remains a single, phase-coherent spin wave.

This phase stability enables the bare two-level array to coherently store and release optical excitations without cavities or shelving into auxiliary internal states (Fig.~\ref{fig:catch_release}). After the initial $\pi$ imprint transfers a caught excitation into $\ket{\mathbf{k}_\pi}$, we turn the 488~nm superlattice completely off: the excitation remains stored directly as an oscillating optical dipole, trapped in free space solely by destructive interference across the monolayer. During programmable dark holds of $20$, $40$, and $60\,\mu\mathrm{s}$, the stored population follows a single subradiant decay envelope without extra loss, retaining over two-thirds of the caught excitation at $60\,\mu\mathrm{s}$. This storage window spans three single-atom lifetimes, over which isolated atoms lose $95\%$ of their population, and nearly thirty superradiant lifetimes, over which the unswitched bright mode would decay by twelve orders of magnitude. At any chosen hold time, applying a second $\pi$ pulse immediately restores rapid decay at the superradiant rate (Fig.~\ref{fig:catch_release}b), releasing the stored optical excitation back into the collective bright mode on command.

\section{Cavity-free single-mode coupling}
\label{sec:directionality}
A photonic interface also requires channeling collective emission efficiently into a single propagating optical mode. Varying the incident angle of the excitation beam sets a linear phase gradient across the monolayer, steering superradiant emission into phase-matched outgoing beams at controllable polar and azimuthal angles. For out-of-plane illumination, mirror symmetry across the monolayer splits this radiation equally between its upper and lower faces, capping collection into any single outgoing beam at $50\%$~\cite{solomons_universal_2024}. Tilting the incident wavevector toward the light-cone boundary ($|\mathbf{k}_\parallel| \simeq k_\lambda$) brings these upward and downward lobes together until they merge into one forward beam propagating along the atomic plane (Fig.~\ref{fig:directionality}a). Because the subwavelength spacing ($a < \lambda/2$) suppresses all higher diffraction orders, collective emission concentrates exclusively into this single edge-directed mode.

We capture this beam along a separate in-plane excitation axis aligned with a single preinstalled in-vacuum lens of modest numerical aperture ($\mathrm{NA} = 0.22$; Methods~\ref{subsec:photon_detection}, \ref{subsec:geometry}), covering just $1.2\%$ of the $4\pi$ solid angle, and couple the collected photons into either a multimode or a single-mode optical fiber leading to a single-photon avalanche diode (Fig.~\ref{fig:directionality}b and Methods~\ref{subsec:photon_detection}). Exciting the in-plane mode delivers a superradiant burst through the fiber, boosting the peak photon arrival rate by more than 500-fold over an uncorrelated baseline measured in the identical geometry (Fig.~\ref{fig:directionality}c). We establish this baseline by applying the resonant ground-state blowout pulse immediately after excitation, projectively collapsing surviving atoms into the excited state and eliminating collective dipole coherence so that they radiate independently in all directions. Comparing the two traces shows that roughly one order of magnitude in peak rate comes from accelerated superradiant decay compressing the pulse in time, while a factor of 60 comes from concentrating emission into this $1.2\%$ solid angle.

\begin{figure}[t]
    \centering
    \includegraphics[width=0.98\columnwidth]{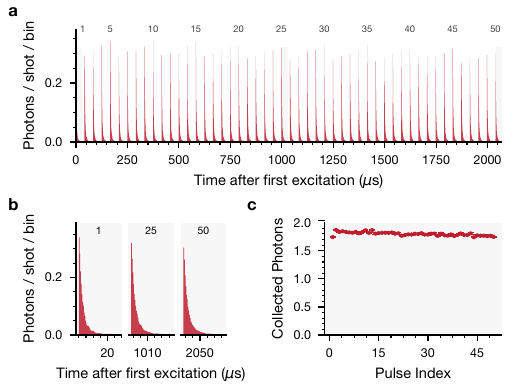}
    \caption{
    \textbf{Reload-free operation across 50 consecutive excitation-emission cycles.}
    Tight Lamb-Dicke confinement and weak excitation suppress recoil and dipolar heating, allowing a single trapped monolayer to sustain directional collective emission without intermediate cooling or reloading.
    \textbf{a.} Non-destructive photon detection through the single-mode fiber records 50 consecutive superradiant excitation-emission cycles spaced by $40\,\mu\mathrm{s}$ across a $2\,\mathrm{ms}$ pulse train.
    \textbf{b.} Expanded views of pulses 1, 25, and 50 show that the temporal profile of the superradiant burst remains unchanged throughout the sequence.
    \textbf{c.} The collected photon yield per pulse stays nearly uniform from the first cycle to the fiftieth, declining by only $0.1\%$ per cycle.
    }
    \label{fig:recycle}
\end{figure}

Our single $\mathrm{NA} = 0.22$ lens captures $70(3)\%$ of all photons radiated by the array into a multimode fiber, matching the $70\pm4.5\%$ prediction of coupled-dipole simulations for our finite system (Fig.~\ref{fig:directionality}d). We extract this by normalizing the cumulative fiber photon counts against microscopically measured atomic decays and calibrated optical and detector losses, and accounting for uncoated fiber-facet reflections in theory (Methods~\ref{subsec:photon_detection}). Surpassing the $50\%$ per-beam bound of bidirectional out-of-plane emission provides evidence that radiation from both faces of the monolayer interferes constructively along the array plane. Replacing the multimode fiber with a single-mode fiber tests the spatial coherence of this wavefront and yields a single-mode coupling efficiency of $41(2)\%$, matching the $41\pm2\%$ circular Gaussian-mode overlap predicted by coupled-dipole theory (Fig.~\ref{fig:directionality}d)~\cite{solomons_universal_2024, manzoni_optimization_2018}. Even without a cavity or mode-shaping optics, a bare atomic monolayer in free space thus channels nearly half of its total emission into a single Gaussian mode. The difference between $70\%$ lens capture and $41\%$ single-mode coupling reflects the narrower beam divergence along the atomic plane than perpendicular to it; matching this elliptical aspect ratio with a cylindrical lens alongside unobstructed high-aperture collection raises the theoretical single-mode Gaussian overlap to $97\%$ for our array. By optical reciprocity, our measured coupling already establishes the monolayer as a mode-matched receiver capable of absorbing a time-reversed photon wavepacket from the corresponding single optical mode with $41(2)\%$ efficiency~\cite{solomons_universal_2024, manzoni_optimization_2018}.

Whereas site-resolved microscopy destructively reads out the array in a single shot, fiber detection leaves the subwavelength monolayer intact for repeated collective operation. Detecting through the single-mode fiber, we drive the in-plane excitation–emission cycle 50 consecutive times on a single loaded array, producing sustained superradiant bursts across the entire $2\,\mathrm{ms}$ train, with collected photon yields per pulse remaining nearly uniform from the first cycle to the fiftieth (Fig.~\ref{fig:recycle}). Tight confinement in the Lamb--Dicke regime combined with weak excitation below one scattered photon per atom suppresses recoil and dipole--dipole heating throughout the sequence, sustaining directional collective emission across all 50 cycles without intermediate cooling or reloading, with the collected photon yield decreasing by only 0.1\% per cycle.

\section{Discussion}
Our results establish the spatial phase of a subwavelength atomic array as a coherent, reversible control parameter over collective radiative coupling. Shifting optical excitations across the free-space light-cone boundary tunes both population and coherence lifetimes by two orders of magnitude, while site-resolved Ramsey interferometry directly resolves the underlying spatial phase patterns. Operating just inside the same light-cone boundary channels emission into a single lens with $70(3)\%$ efficiency and into a single-mode fiber with $41(2)\%$ efficiency, sustained across 50 reload-free excitation cycles. Rather than relying on separate physical degrees of freedom for fast optical access and long-lived radiative protection, the monolayer realizes both within a single closed optical transition. Together, these capabilities transform collective radiative interference from an intrinsic property of subwavelength matter into a dynamically programmable resource for quantum optics.

This momentum-space control opens immediate avenues for cavity-free photonic interfaces that avoid placing dielectric mirrors or nanophotonic surfaces near the atoms~\cite{goban_atomlight_2014,reiserer_cavity-based_2015,dordevic_entanglement_2021,ocola_control_2024}, preserving full optical access for microscopy and keeping the environment pristine for surface-sensitive Rydberg states. Moreover, unlike a cavity fixed to a single spatial mode, the two-dimensional Brillouin zone outside the light cone hosts a large manifold of orthogonal dark modes within a single monolayer~\cite{asenjo-garcia_exponential_2017,zhang_subradiant_2020,rubies-bigorda_photon_2022}. Imprinting two-dimensional or time-varying phase patterns can multiplex excitations across distinct dark wavevectors, route released light into coherent superpositions of output angles, and shape emitted photon wavepackets~\cite{bekenstein_quantum_2020,ballantine_quantum_2021,rubies-bigorda_photon_2022,solomons_multichannel_2023}. In the weak-excitation limit, the same coupled-dipole dynamics govern single-photon amplitudes, extending our protocol to single-photon catch and release~\cite{ballantine_quantum_2021,rubies-bigorda_photon_2022}.

More broadly, catching light in subradiant modes differs fundamentally from ground-state spin shelving because excitations remain active on the optical transition~\cite{rubies-bigorda_photon_2022}. Trapped spin waves continue to accumulate optical phase while shielded from radiative decay. Extending optical coherence nearly an order of magnitude past the single-atom $2\tau$ limit therefore enables subradiant Ramsey interrogation in dense optical lattice clocks, followed by fast superradiant readout on demand~\cite{ostermann_protected_2013, ostermann_protected_2014, ludlow_optical_2015, henriet_critical_2019, hutson_observation_2024}. At higher excitation densities, suppressing radiative loss while keeping resonant dipole--dipole exchange and two-level saturation intact substantially boosts the ratio of coherent optical interactions to dissipation~\cite{wang_universal_2026, rusconi_exploiting_2021, wang_multiexcitation_2026}. Complementing the decay-induced spatial correlations recently observed in this platform~\cite{douglas_many-body_2026}, deterministic dark-state preparation opens a low-loss window for multiple optical excitations to scatter, bind, or acquire Rydberg-mediated conditional phases~\cite{srakaew_subwavelength_2023}. Subsequent phase switching can then map those interaction dynamics onto directional light~\cite{ji_superradiant_2023} or release many-body correlations directly into entangled multi-photon states~\cite{moreno-cardoner_quantum_2021, rubies-bigorda_deterministic_2025}.

\textit{Note:} During the completion of this work, we became aware of related work demonstrating multi-photon preparation of coherent out-of-light-cone excitations in a subwavelength rubidium atom array~\cite{adler_coherent_2026}.

\begin{acknowledgments}
We thank Ana Asenjo-Garcia and Darrick Chang for insightful discussions. 

\textbf{Funding:} We are supported by U.S. Department of Energy Quantum Systems Accelerator DE-AC02-05CH11231, National Science Foundation Center for Ultracold Atoms PHY-2317134, National Science Foundation PHY-2207972, Army Research Office Defense University Research Instrumentation Program W911NF20-1-0104, Office of Naval Research Vannevar Bush Faculty Fellowship N00014-18-1-2863, Defense Advanced Research Projects Agency Optimization with Noisy Intermediate-Scale Quantum Devices W911NF-20-1-0021, Army Research Office Grant W911NF20-1-0163, and Gordon and Betty Moore Foundation Grant GBMF11521. A.D. acknowledges support from the NSF Graduate Research Fellowship Program Grant DGE2140743. 

\textbf{Author contributions:} A.D., M.S., R.J., and S.B. ran experiments and analyzed experimental data. A.D., M.S., R.J., and S.B. contributed to the experimental apparatus. A.D. conceived the experiment. A.P., A.D., O.R.-B., and Y.W. developed analytical models and performed numerical simulations. M.G. and S.F.Y. supervised the work. All authors discussed the results and contributed to the manuscript.

\textbf{Competing interests:} M.G. is a cofounder, shareholder, and consultant of QuEra Computing. S.F.Y. is also a shareholder of QuEra Computing. All other authors declare no competing interests.
\end{acknowledgments}

\section{Methods}
\setcounter{figure}{0}
\renewcommand{\thefigure}{M\arabic{figure}}
\setcounter{equation}{0}
\renewcommand{\theequation}{M\arabic{equation}}

\subsection{Atomic array and optical transition}
\label{subsec:array_prep}
Each experimental sequence begins with a Bose--Einstein condensate of $^{168}$Er atoms
in the stretched ground state $|g\rangle = |J = 6, m_J = -6\rangle$
\cite{phelps_sub-second_2020, su_dipolar_2023}.
The atoms are loaded into a single two-dimensional layer of a \qty{1030}{nm}
pulsed-laser vertical lattice and then into a \qty{532}{nm} horizontal
square lattice, where they form a Mott insulator with more than 93\% filling.
This gives an ordered atomic array with spacing $a = \qty{266}{nm}$.
No potential-shaping optics are used, so the Gaussian lattice beams produce
circular or elliptical shaped arrays.
By adjusting the evaporation and loading parameters we tune the atom number,
which lies between $N = 700$ and $N = 1800$ for all measurements in Figs.~1--5.
The nominal ground-state trap frequencies are
$\nu_x = \qty{44.9}{kHz}$, $\nu_y = \qty{46.3}{kHz}$ and $\nu_z = \qty{23.9}{kHz}$.

We address the atoms on erbium's closed $\lambda = \qty{841}{nm}$ transition,
with natural linewidth $\Gamma/2\pi = \qty{8}{kHz}$, which couples $|g\rangle$
to the excited state $|e\rangle = |J' = 7, m_{J'} = -7\rangle$ via $\sigma^-$ light.
From the stretched state, the competing $\pi$ and $\sigma^+$ transitions are
intrinsically weaker than $\sigma^-$, by factors of 7 and 91 in line strength,
and an in-plane bias field further detunes them from the $\sigma^-$ resonance
(Methods~\ref{subsec:geometry}).

\subsection{Site-resolved imaging and Pauli readout}
\label{subsec:Imaging}
We image the atoms with single-site resolution using a tunable-spacing
accordion lattice \cite{su_dipolar_2023,su_fast_2025}.
The atoms are handed over from the \qty{532}{nm} lattice into a tunable spacing
\qty{488}{nm} accordion lattice set to the same \qty{266}{nm} spacing,
which is then expanded to \qty{3}{\um}, and imaged by fluorescence on the \qty{30}{MHz} wide
broad \qty{401}{nm} transition
\cite{su_fast_2025}.

The same broad transition lets us read out the excited-state population
much faster than the collective dynamics.
After the chosen evolution time, a resonant \qty{401}{nm} pulse of duration \qty{1}{\mu s}
removes the atoms in $|g\rangle$, while atoms in $|e\rangle$ do not scatter
this light and remain in the lattice.
Because this blowout is far shorter than the superradiant lifetime
$T_1^0 = \qty{2.15}{\us}$, it freezes the excited-state pattern at the chosen time.
After waiting many excited-state lifetimes for the remaining atoms to decay
to $|g\rangle$, we image them with single-site resolution and previously described. 
Each image is thus a single-shot, site-resolved projective measurement of the
Pauli operator $\sigma^z_j$ for every atom $j$.

To measure the transverse components, we insert a resonant \qty{841}{nm}
$\pi/2$ pulse with phase $\phi'$ before the blowout (Fig.~2a).
It maps $\cos\phi'\sigma^x_j + \sin\phi'\sigma^y_j$ onto $\sigma^z_j$,
so the same readout yields site-resolved $\sigma^x_j$ and $\sigma^y_j$
for $\phi' = \ang{0}$ and \ang{90}.
Because the readout pulse comes from the same beam as the excitation pulse,
the measured phase is referenced to $\mathbf k_0$. 
Scanning $\phi'$ gives a Ramsey fringe at every site, whose phase is the
local dipole phase and whose contrast measures the coherence.
These site-resolved Pauli measurements underlie the phase tomography and the
$T_1$ and $T_2$ measurements described in Methods~\ref{subsec:coherence}.

\subsection{Phase Imprinting}
\label{subsec:phase imprinting}
As described in the main text, we control the radiative properties
of the excitations by imprinting a site-resolved phase shift on the optical dipoles
using \qty{488}{nm} light.
At this wavelength, the ground and excited states of the \qty{841}{nm}
transition have different polarizabilities, $\alpha_g$ and $\alpha_e$, with $\alpha_e/\alpha_g \simeq 0.6$. Off-resonant light of intensity $I(\mathbf r)$ shifts the transition
frequency by $\delta(\mathbf r) = -(\alpha_e-\alpha_g)I(\mathbf r)/(2\epsilon_0 c\hbar)$.  Because $\alpha_e<\alpha_g$, illuminated sites precess faster than unilluminated sites and accumulate a relative phase shift. A pulse of duration $t_{\mathrm{imp}}$ thus imprints a phase
$\delta(\mathbf r_j)t_{\mathrm{imp}}$ on the atom at $\mathbf r_j$.
To engineer a phase shift we apply the \qty{488}{nm} light as a superlattice of period $2a$, twice the lattice spacing,
along one lattice axis, $x$.
This divides the array into alternating rows A and B at different intensities,
which accumulate a relative phase
$\phi_{\mathrm{imp}} = (\delta_A-\delta_B)t_{\mathrm{imp}}$,
where $\delta_A$ and $\delta_B$ are the transition-frequency shifts
on the two sets of rows.
Because this staggered phase repeats every two rows, it can only shift
the quasimomentum by $\pm\pi/a$ along $x$; the two shifts differ by the
reciprocal lattice vector $(2\pi/a)\hat{\mathbf x}$ and reach the same mode.
The imprint therefore couples $|\mathbf k_0\rangle$ only to
$|\mathbf k_\pi\rangle$, the spin wave with wavevector
$\mathbf k_\pi = \mathbf k_0 + (\pi/a)\hat{\mathbf x}$,
whose amplitudes are those of $|\mathbf k_0\rangle$
with the sign flipped on rows B:
\begin{equation}
|\mathbf k_0\rangle \to \cos\tfrac{\phi_{\mathrm{imp}}}{2}|\mathbf k_0\rangle
- i\sin\tfrac{\phi_{\mathrm{imp}}}{2}|\mathbf k_\pi\rangle
\label{eq:imprint}
\end{equation}
up to a global phase.
The transfer is complete for $\phi_{\mathrm{imp}} = \pi$,
at $t_{\mathrm{imp}} = t_\pi$.
Whether this mode is dark depends on the direction of $\mathbf k_0$.
For in-plane excitation ($|\mathbf k_0| \approx k_\lambda$),
$\mathbf k_\pi$ folded into the first Brillouin zone lies outside the
light cone only if $\mathbf k_0$ makes an angle larger than
$\arccos[\lambda/(4a)] \approx \ang{38}$ with $x$,
which sets our choice of excitation beams (Methods~\ref{subsec:geometry}).

We generate the superlattice with one axis of the tunable-spacing
\qty{488}{nm} accordion lattice used for imaging,
projected through the microscope objective \cite{su_dipolar_2023,su_fast_2025}.
Its two beams enter the objective parallel to each other,
with a separation set by a galvo-driven periscope,
and interfere in the atom plane at an angle fixed by that separation,
which tunes the period $d$.
A phase plate in one beam, tilted by a second galvanometer,
sets their relative phase and translates the accordion lattice along $x$.
For the imprint we set $d = 2a$ and center the intensity maxima on rows A
and the minima on rows B.
Every atom then sits at an intensity extremum, so $\phi_{\mathrm{imp}}$
is insensitive to first order to the atomic position spread and to fringe drift.

We first calibrate the period $d$ and then the position of the accordion lattice.
A coarse setting $d \approx 2a$ comes from the separation of the two beams
on a camera imaging the $k$-space of the atom plane.
Any residual mismatch shifts the accordion lattice gradually relative to the
rows across the array, producing a moiré in $\phi_{\mathrm{imp}}$.
To remove it, we use the atoms themselves as a probe.
We transfer them from the \qty{532}{nm} lattice into the accordion lattice,
with the axis along $x$ at period $d$ and the orthogonal axis at spacing $a$,
aligned to the \qty{532}{nm} lattice sites.
After a \qty{100}{ms} hold, we measure the remaining atom number from the
total fluorescence, similar to the phase calibration of the imaging
accordion \cite{su_fast_2025}.
As we translate the accordion lattice along $x$ by tilting the phase plate,
the atom number oscillates with the lattice position.
At $d = 2a$, every row sees the same local phase of the accordion lattice
and the oscillation has full contrast, whereas a mismatch averages over
this phase across the array and washes the contrast out.
We therefore repeat the scan for several values of $d$ around $2a$
and fix $d$ at maximal contrast.

With $d$ fixed, we calibrate the blue accordion phase and duration alignment from the atom radiation response.
We prepare $|\mathbf k_0\rangle$, apply a superlattice pulse short enough
that $\phi_{\mathrm{imp}} < \pi$, wait a time $t_w$ with
$T_1^0 \ll t_w \ll T_1^\pi$, and count the atoms remaining in $|e\rangle$.
Because $|\mathbf k_0\rangle$ decays during $t_w$, this measures the
transferred fraction $\sin^2(\phi_{\mathrm{imp}}/2)$ of Eq.~(\ref{eq:imprint}),
which peaks when the maxima and minima sit exactly on alternate rows.
Keeping $\phi_{\mathrm{imp}} < \pi$ prevents over-rotation from turning
this peak into a dip.
Scanning $t_{\mathrm{imp}}$ at this position then gives the coherent
oscillation between $|\mathbf k_0\rangle$ and $|\mathbf k_\pi\rangle$
of Fig.~\ref{fig:coherent_transfer}c, whose first maximum sets $t_\pi$. Note that $t_\pi$ varies between figures depending on the available laser power.

\subsection{Characterizing super- and subradiant modes}
\label{subsec:coherence}

\begin{figure}[h!]
    \centering
    \includegraphics[width=0.98\columnwidth]{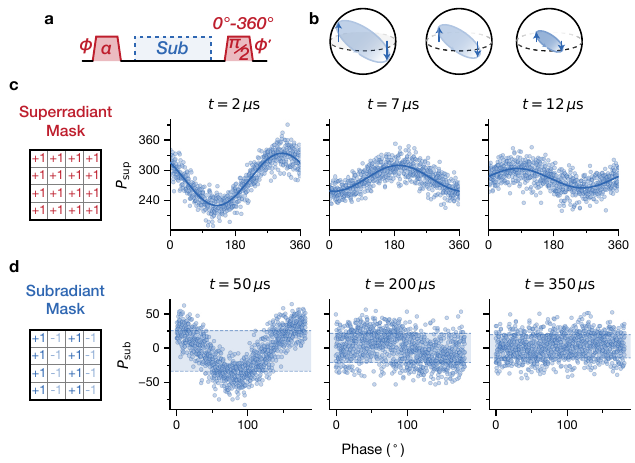}
    \caption{\textbf{Ramsey measurement of the optical coherence.}
    \textbf{(a)} Pulse sequence: an excitation pulse with phase $\phi$,
    an optional phase imprint into $|\mathbf k_\pi\rangle$ and a hold, then a
    $\pi/2$ readout pulse with phase $\phi'$ scanned from \ang{0} to \ang{360}.
    \textbf{(b)} Bloch-sphere picture of the readout.
    \textbf{(c)} Superradiant mode: Ramsey fringes in $P_{\mathrm{sup}}$,
    obtained with a uniform mask, at $t = 2$, 7 and \qty{12}{\us}.
    \textbf{(d)} Subradiant mode: fringes in $P_{\mathrm{sub}}$, obtained with
    a row-alternating mask, at $t = 50$, 200 and \qty{350}{\us}.}
    \label{fig:T2_supplement}
\end{figure}

We characterize the superradiant mode $|\mathbf k_0\rangle$ and the subradiant
mode $|\mathbf k_\pi\rangle$ with three measurements, all based on the
site-resolved readout of Methods~\ref{subsec:Imaging},
the population lifetime $T_1$, the coherence time $T_2$,
and site-resolved phase tomography.
In all three, we prepare the mode with a resonant \qty{841}{nm} pulse that is
short compared with the superradiant lifetime $T_1^0$. For the quantitative $T_1$ and $T_2$ measurements, we excite $\sim 3\%$ of the atoms.
This keeps the array in the low-excitation regime, where the coupled-dipole
dynamics are approximately linear and similar to those of a single excitation
(Methods~\ref{subsec:theory}).

\subsubsection{Population lifetime}
We prepare $|\mathbf k_0\rangle$ with a \qty{0.3}{\mu s} excitation pulse on the
\qty{841}{nm} transition. To prepare $|\mathbf k_\pi\rangle$, we follow this
pulse with a phase-imprint pulse of $t_\pi = \qty{4.5}{\us}$
(Methods~\ref{subsec:phase imprinting}).
We then wait a variable time before imaging and count the remaining excitations, $N_e(t)$.
For all lifetime data presented here, we restrict the analysis to a central region of sites, where the filling is reliably uniform.
For the subradiant mode, the first data point is taken at \qty{2}{\us}
to let residual superradiant population decay;
the fitted $T_1$ changes little whether or not this point is included.
We fit the superradiant decay, recorded up to \qty{6}{\us}, with
$N_e(t) = Ae^{-t/T_1} + c$, and the subradiant decay, recorded up to
\qty{210}{\us}, with $N_e(t) = Ae^{-t/T_1}$.
We omit the offset in the subradiant fit because the excitation number
should approach zero at long times, a choice supported by a reduced $\chi^2$
closer to 1. 
In the superradiant case, the initial excitation may contain a small portion
of less superradiant or even subradiant modes, which do not fully decay within
the \qty{6}{\us} window and act as additional, slower time scales;
the offset $c$ approximates their contribution.

\subsubsection{Coherence time}
We measure $T_2$ with a Ramsey sequence (Fig.~\ref{fig:T2_supplement}a,b).  We apply a weak \qty{0.3}{\micro\second} pulse with arbitrary phase  $\phi$  to create a small coherent excitation ($\alpha\ll\pi/2$) prepared in the $|\mathbf k_0\rangle$ mode. When instead preparing the $|\mathbf k_\pi\rangle$ mode, we follow the initial excitation with a phase imprint of duration $t_\pi$. After a hold time $t$, we apply a stronger second \qty{0.3}{\micro\second} readout pulse with phase $\phi'$, calibrated to perform a $\pi/2$ rotation. The readout pulse maps the in-plane Pauli operator
$\sigma^{\phi'}_j = \cos\phi'\sigma^x_j + \sin\phi'\sigma^y_j$, referenced to $\mathbf k_0$ , onto the excited state population, which is measured site by site
after ground-state blowout (Methods~\ref{subsec:Imaging}).
Varying $\phi'$ rotates the measured quadrature through the $x$--$y$ plane, and the measured excited-state probability therefore traces out a sinusoidal Ramsey fringe as $\phi'$ is varied. The magnitude of this oscillation reflects the global transverse coherence of the atom's optical dipole with respect to the drive laser.  At each hold time, we scan $\phi'$ from \ang{0} to \ang{360} in steps of
\ang{2}, and we repeat this scan for a series of hold times.
We use the same central region as for $T_1$. Here, this choice also removes
the effects of fluctuating interactions at the edge of the cloud and of
shot-to-shot fluctuations in its shape and size.

To extract the coherence of one mode, we project the site-resolved signal
onto that mode's spatial pattern, $P_s(\phi') = \sum_j s_j n_j(\phi')$,
where $n_j$ is the occupation of site $j$ in the image.
This measures the collective in-plane spin $\sum_j s_j\sigma^{\phi'}_j$
of the mode.
A uniform mask, $s_j = 1$, selects $|\mathbf k_0\rangle$ and gives
$P_{\mathrm{sup}}$ (Fig.~\ref{fig:T2_supplement}c).
A staggered mask, $s_j = +1$ on rows A and $-1$ on rows B, selects
$|\mathbf k_\pi\rangle$ and gives $P_{\mathrm{sub}}$
(Fig.~\ref{fig:T2_supplement}d).
Because the staggered mask sums to nearly zero, it also removes spatially
uniform contributions: the uniform background after the readout,
shot-to-shot fluctuations of the atom number and excitation, and atoms that
have already decayed to $|g\rangle$, none of which carry the alternating pattern.

The two modes require different care in extracting the contrast.
The superradiant coherence decays within a few microseconds,
much faster than technical dephasing in the experiment.
For $|\mathbf k_0\rangle$, a simple sinusoidal fit therefore suffices.
We fit $P_{\mathrm{sup}}(\phi')$ at each hold time with a sinusoid
and fit its amplitude with $Ae^{-t/T_2} + c$.
The subradiant coherence instead persists for hundreds of microseconds,
long enough for slow drifts of the laser frequency or the magnetic field
to shift the oscillation phase from shot to shot.
For $|\mathbf k_\pi\rangle$, we take the standard deviation $\sigma$ of
$P_{\mathrm{sub}}$ over the $\phi'$ scan as the measure of coherence.
Because $\phi'$ samples the full circle uniformly, random phase shifts
leave the sampled phases uniformly distributed and $\sigma$ unchanged.
Together with the staggered mask, this makes the subradiant measurement
insensitive to both global fluctuations and shot-to-shot phase noise,
so that it probes the phase coherence across the array within each shot. At each hold time $t$, we calculate the standard deviation $\sigma(t)$
of $P_{\mathrm{sub}}$ over the Ramsey phase scan. We subtract the
independently measured background variance $\sigma_{\mathrm{bg}}^2$
to obtain the coherence signal
$C(t) = \sqrt{\sigma(t)^2 - \sigma_{\mathrm{bg}}^2}$.
We fit $C(t)$ to $C_0 e^{-t/T_2}$. This approach does not suit $|\mathbf k_0\rangle$, whose uniform mask retains the global fluctuations that would add to $\sigma$.

\subsubsection{Phase tomography}
Phase tomography resolves the spatial phase pattern that distinguishes
the two modes (Fig.~\ref{fig:coherent_transfer}a).
We prepare $|\mathbf k_0\rangle$ with a resonant pulse of phase $\phi$, 
and optionally prepare $|\mathbf k_\pi\rangle$ by following this pulse with the superlattice
imprint. We then apply a $\pi/2$ readout pulse of scanned phase $\phi'$.
From the dependence of each site's excited-state population on $\phi'$,
we reconstruct both the amplitude and the phase of its optical dipole,
referenced to $\mathbf k_0$.
The resulting phase maps are approximately uniform for $|\mathbf k_0\rangle$ and alternate
by $\pi$ between rows for $|\mathbf k_\pi\rangle$ (Fig.~\ref{fig:coherent_transfer}a).

The same technique, applied at each superlattice pulse duration
$t_{\mathrm{imp}}$, tracks the transfer between the two modes in Fig.~\ref{fig:coherent_transfer}b,c
(Methods~\ref{subsec:phase imprinting}).
To follow this oscillation, we combine the amplitude and phase
maps reconstructed at each $t_{\mathrm{imp}}$ into a complex field and Fourier transform it (Methods~\ref{subsec:coherence}). The resulting Fourier-power spectrum contains peaks at $\mathbf k_0$ and at $\mathbf k_\pi$, shifted by $\Delta k = \pi/a$ along $x$. We fit the peaks to two-dimensional Gaussians and use the fitted widths to define an integration window containing more than $99.9\%$ of the integrated power of the fitted Gaussian. Integrating the measured Fourier power within these windows gives the power associated with each collective mode, $P_0$ for the $\mathbf k_0$ mode and $P_\pi$ for the $\mathbf k_\pi$ mode. Fig.~\ref{fig:coherent_transfer}c shows the corresponding mode
fractions, $P_0/(P_0+P_\pi)$ and $P_\pi/(P_0+P_\pi)$, together with
the summed power $P_0+P_\pi$, normalized to its peak.
\label{subsec:phase_tomography}

\subsection{Photon detection and collection efficiency}
\label{subsec:photon_detection}

Photons emitted near the array plane are collected along the dedicated in-plane excitation axis of Fig.~\ref{fig:geometry}d by an in-vacuum aspheric lens of numerical aperture $\mathrm{NA} = 0.22$, whose upper edge is slightly cropped by the vertical microscope objective to an effective vertical $\mathrm{NA}$ of $0.185$ above the atomic plane while retaining the full $0.22$ acceptance below and in plane, covering $1.2\%$ of the $4\pi$ solid angle (Fig.~\ref{fig:directionality}b and Fig.~\ref{fig:geometry}d). The collimated beam exits the vacuum chamber through a viewport and passes through spherical relay telescopes that adjust the beam diameter without cylindrical or spatial mode-shaping optics. A second aspheric lens couples the light into either a multimode or a single-mode optical fiber connected to a single-photon avalanche diode (SPAD; Excelitas SPCM-AQRH-14-FC). Because the monolayer couples strongly to this grazing-incidence mode, a weak $0.3\,\mu\mathrm{s}$ resonant pulse suffices to excite the array while keeping the transmitted drive flux well below the SPAD saturation threshold; no optical shutter or electronic gating is required, and we isolate collective emission from the excitation light simply by starting the photon-counting window immediately after the drive pulse turns off. We perform coarse alignment by coupling light from the excitation path into the collection fiber, and refine the alignment by maximizing the detected superradiant counts from the array.

To determine the absolute collection and fiber-coupling efficiencies (Fig.~\ref{fig:directionality}d), we interleave microscopic measurements of the excited-state atom number $N_e(t)$ with time-resolved fiber photon counting under identical preparation conditions, acquiring the multimode and single-mode datasets in separate experimental runs. In the microscopy shots, we scan the delay $t$ between the end of the $841\,\mathrm{nm}$ excitation pulse and the $1\,\mu\mathrm{s}$ resonant $401\,\mathrm{nm}$ ground-state blowout pulse from $0$ to $10\,\mu\mathrm{s}$ to determine the cumulative number of decayed excitations, $\Delta N_e(t) = N_e(0) - N_e(t)$. Because the multimode and single-mode runs are acquired separately, $\Delta N_e(t)$ is calibrated independently within each interleaved dataset. In the interleaved photon-counting shots, we delay the blowout pulse to $1\,\mathrm{ms}$ after excitation so that all optical excitations decay undisturbed while the SPAD records the full emission trace. For the uncorrelated baseline in Fig.~\ref{fig:directionality}c, we apply the $401\,\mathrm{nm}$ blowout pulse immediately after excitation ($t = 0$), removing ground-state atoms and projectively collapsing surviving excited atoms so that they decay independently over the full $4\pi$ solid angle according to the single-atom $\sigma^-$ dipole radiation pattern. For the repeated-cycling measurement in Fig.~\ref{fig:recycle}, we omit the blowout pulse altogether and drive $50$ consecutive excitation-emission cycles spaced by $40\,\mu\mathrm{s}$ on a single loaded array.

The SPAD TTL output is recorded continuously on an oscilloscope (PicoScope 2208B MSO) triggered by the same TTL signal that triggers the $841\,\mathrm{nm}$ excitation pulse, and background counts measured after collective decay is complete are subtracted. No dead-time correction is applied, making the reported efficiencies slightly conservative during the initial peak of the superradiant burst and producing the slight early-time rise in $\eta(t)$ visible in the insets of Fig.~\ref{fig:directionality}d. In the microscopy data, $t = 0$ corresponds to applying the blowout pulse immediately at the end of the excitation pulse; we align the photon arrival trace to this reference by setting the temporal offset to exclude the $0.3\,\mu\mathrm{s}$ excitation pulse from the counting window, consistent with the expected optical and electronic delays within our timing resolution.

At each wait time $t$, we extract the fiber-coupled collection efficiency (multimode fiber) and single-mode coupling efficiency (single-mode fiber) from the ratio of cumulative background-subtracted detected photons $N_{\mathrm{det}}(t)$ to cumulative atomic decays $\Delta N_e(t)$, corrected for downstream optical and detector losses up to the fiber input facet:
\begin{equation}
\eta(t) = \frac{N_{\mathrm{det}}(t)}{\eta_{\mathrm{opt}}\,\eta_{\mathrm{SPAD}}\,\Delta N_e(t)}.
\end{equation}
We determine a combined optical transmission of $\eta_{\mathrm{opt}} = 0.653$ from the atomic array to just before the fiber input facet by measuring the end-to-end transmission of an $841\,\mathrm{nm}$ calibration beam passed through the chamber, in-vacuum aspheric lens, exit viewport, relay telescopes, and fiber-coupling aspheric lens, and dividing out the $2\%$ per-surface reflection of the entry viewport. To calibrate the SPAD detection efficiency independently, we couple $841\,\mathrm{nm}$ light into the collection fiber, measure the optical power exiting the fiber on a calibrated power meter, insert a characterized neutral-density filter upstream to attenuate the flux into the linear single-photon counting regime without disturbing the fiber alignment, and compare the resulting SPAD count rate to the attenuated photon flux, yielding $\eta_{\mathrm{SPAD}} = 0.40$. Together, these calibrations give a multiplicative correction factor of $(\eta_{\mathrm{opt}}\eta_{\mathrm{SPAD}})^{-1} \approx 3.83$, while leaving spatial mode matching and Fresnel reflections across both uncoated fiber facets ($T_{\mathrm{F}} \approx 0.933$) inside $\eta(t)$. In Fig.~\ref{fig:directionality}d, the gray curves show $N_{\mathrm{det}}(t)/\eta_{\mathrm{SPAD}}$, correcting only for detector efficiency, whereas the red curves show $N_{\mathrm{det}}(t)/(\eta_{\mathrm{opt}}\eta_{\mathrm{SPAD}})$, yielding efficiencies of $70(3)\%$ into the multimode fiber and $41(2)\%$ into the single-mode fiber.

\paragraph*{Theoretical collection and mode-matching efficiencies.}
We compute the expected efficiencies from linear coupled-dipole simulations on the experimental array geometry in the weak-excitation regime, with no free scaling parameters. In the configuration of Fig.~\ref{fig:geometry}d, the grazing-incidence, vertically polarized ($\hat{\mathbf{z}}$) excitation beam drives the closed $|g\rangle \to |e\rangle$ ($\sigma^-$) transition via its projection onto the circular unit transition dipole $\hat{\mathbf{d}}$ defined by the in-plane bias magnetic field $\mathbf{B}$. Evolving the atomic coherence vector $\boldsymbol{\beta}(t)$ under this drive, we evaluate the dimensionless far-field electric-field amplitude radiated into unit direction $\hat{\mathbf{n}}$ at cone angle $\theta_c$ from the collection axis:
\begin{equation}
\mathbf{E}(\hat{\mathbf{n}}, t) = (\mathbb{I} - \hat{\mathbf{n}}\hat{\mathbf{n}}^{\mathsf{T}})\hat{\mathbf{d}} \sum_{j=1}^{N} \beta_j(t)\, e^{-i k_\lambda \hat{\mathbf{n}}\cdot \mathbf{r}_j}.
\end{equation}
We integrate the radiated angular power over the clipped lens solid angle $\Omega_{\mathrm{NA}}$ ($\sin\theta_c \le 0.22$, bounded vertically above the array plane by $\hat{\mathbf{n}}\cdot\hat{\mathbf{z}} \le 0.185$) and over time, normalized by the total radiated population $\int_0^\infty \boldsymbol{\beta}^\dagger(t)\boldsymbol{\Gamma}\boldsymbol{\beta}(t)\,dt$ (with single-dipole normalization $\int_{4\pi} |(\mathbb{I} - \hat{\mathbf{n}}\hat{\mathbf{n}}^{\mathsf{T}})\hat{\mathbf{d}}|^2\, d\Omega = 8\pi/3$ for $|\hat{\mathbf{d}}| = 1$, so that $\frac{3\Gamma}{8\pi}\int_{4\pi} d\Omega\, |\mathbf{E}(\hat{\mathbf{n}}, t)|^2 = \boldsymbol{\beta}^\dagger(t)\boldsymbol{\Gamma}\boldsymbol{\beta}(t)$) and multiplied by the Fresnel transmission $T_{\mathrm{F}} \approx 0.933$ across the two uncoated silica facets of the fiber patch cable at $841\,\mathrm{nm}$. This gives the theoretical multimode fiber collection efficiency
\begin{equation}
\eta_{\mathrm{MM}}^{\mathrm{th}} = T_{\mathrm{F}}\,\frac{\frac{3\Gamma}{8\pi}\int_0^\infty dt \int_{\Omega_{\mathrm{NA}}} d\Omega\, |\mathbf{E}(\hat{\mathbf{n}}, t)|^2}{\int_0^\infty dt\, \boldsymbol{\beta}^\dagger(t)\boldsymbol{\Gamma}\boldsymbol{\beta}(t)},
\end{equation}
where the intrinsic clipped-lens capture of $75\%$ yields $\eta_{\mathrm{MM}}^{\mathrm{th}} = 70\pm4.5\%$ into the multimode fiber, matching our measured $70(3)\%$. The uncertainty comes primarily from geometric uncertainty in the cropping of the lens. For single-mode fiber coupling, we project the collected transverse field onto the fundamental circular Gaussian spatial fiber mode mapped to the collection-lens pupil, $g(\theta_c; w_0) \propto \exp(-\sin^2\theta_c / w_0^2)$, normalized over the forward hemisphere ($\int_{\theta_c \le \pi/2} |g|^2\, d\Omega = 1$). Because no polarizer precedes the fiber, the SPAD detects photons coupled into either of two orthonormal transverse polarization modes $\hat{\boldsymbol{\epsilon}}_s(\hat{\mathbf{n}})$ ($s \in \{1, 2\}$, with $\hat{\boldsymbol{\epsilon}}_s(\hat{\mathbf{n}})\cdot\hat{\mathbf{n}} = 0$):
\begin{multline}
\eta_{\mathrm{SM}}^{\mathrm{th}}(w_0) = \frac{3\Gamma T_{\mathrm{F}}}{8\pi \int_0^\infty dt\, \boldsymbol{\beta}^\dagger(t)\boldsymbol{\Gamma}\boldsymbol{\beta}(t)} \\
\times \sum_{s=1}^{2}\int_0^\infty dt\,\left|\int_{\Omega_{\mathrm{NA}}} d\Omega\, g^*(\theta_c; w_0)\,\hat{\boldsymbol{\epsilon}}_s^*(\hat{\mathbf{n}})\cdot\mathbf{E}(\hat{\mathbf{n}}, t)\right|^2,
\end{multline}
where the projected angular waist $w_0 = \lambda f_{\mathrm{c}}/(\pi M f_{\mathrm{a}} w_{\mathrm{f}})$ is set by the transition wavelength $\lambda$, the fiber mode-field radius $w_{\mathrm{f}}$, the fiber-coupling focal length $f_{\mathrm{c}}$, the in-vacuum asphere focal length $f_{\mathrm{a}}$, and the collimated-beam magnification $M$ of the spherical relay telescope from the in-vacuum asphere to the fiber coupler. Because all atoms radiate on the same $\sigma^-$ dipole transition, over $99\%$ of this coupled power resides in a single elliptical fiber polarization mode determined by the transverse projection of $\hat{\mathbf{d}}$ along the collection axis. Across the nominal mode-field diameter tolerance of the single-mode fiber, $\eta_{\mathrm{SM}}^{\mathrm{th}}$ varies by only a few percentage points around $41\pm2\%$ (corresponding to a $44\%$ intrinsic spatial mode overlap before facet reflections), matching our measured $41(2)\%$. The uncertainty comes from mode-field diameter tolerance and lens cropping. Replacing the circular Gaussian profile with an elliptical Gaussian over an unobstructed high-aperture lens with anti-reflection-coated optics ($T_{\mathrm{F}} = 1$) yields the $97\%$ intrinsic single-mode overlap quoted in the main text.

\subsection{Geometry and B-fields}
\label{subsec:geometry}

\begin{figure}[h!]
    \centering
    \includegraphics[width=0.98\columnwidth]{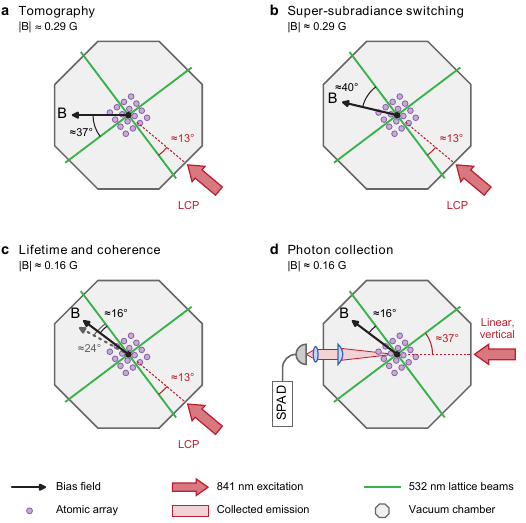}
    \caption{\textbf{Experimental geometry and bias magnetic fields.} Top view of the
    vacuum chamber (gray) with the atomic array (purple) at the crossing of the
    \qty{532}{nm} lattice beams (green), the \qty{841}{nm} excitation beam (red arrow)
    and the in-plane bias magnetic field $\mathbf{B}$ (black arrow), whose magnitude is
    given above each panel. Black and red angles mark the bias field and the excitation
    beam relative to the nearest lattice beam ($\pm$\ang{5}). In
    \textbf{(a)}--\textbf{(c)}, the excitation beam is left-circularly polarized (LCP),
    with handedness defined looking along the propagation direction, and the
    \qty{488}{nm} superlattice for phase imprinting (blue stripes) has the same
    orientation in all three panels. In \textbf{(d)}, a separate excitation beam,
    linearly polarized perpendicular to the array plane, is injected along the axis of
    the in-vacuum asphere, which collects the emission (pink) into a fiber-coupled SPAD.
    In every configuration the light retains a finite $\sigma^-$ component along the
    bias field, driving the closed transition from the stretched ground state. The panels
    show the configurations used for \textbf{(a)} site-resolved phase tomography
    (Fig.~2a), \textbf{(b)} super-subradiance switching and catch and release
    (Figs.~2c, 3b), \textbf{(c)} lifetime and coherence measurements, with the gray dashed arrow indicating the configuration used for the $T_2^0$ measurement(Fig.~2d,e), and
    \textbf{(d)} photon collection (Figs.~4, 5).}
    \label{fig:geometry}
\end{figure} 

Figure \ref{fig:geometry} summarizes the beam and magnetic-field geometries used across the measurements. In all of them, the \qty{841}{nm} excitation beam and the bias magnetic field
lie in the plane of the array.
In every configuration the light has a finite $\sigma^-$ component along the
bias field and therefore drives the closed $|g\rangle \to |e\rangle$ transition.
The bias field shifts the competing $\pi$ and $\sigma^+$ resonances away from
the $\sigma^-$ resonance by $g_e\mu_B B$ and $2g_e\mu_B B$, where
$g_e \approx 1.15$ is the Land\'e factor of $|e\rangle$:
approximately \qty{0.5}{MHz} and \qty{1.0}{MHz} at \qty{0.29}{G}, and
\qty{0.3}{MHz} and \qty{0.6}{MHz} at \qty{0.16}{G}.
The configurations in Fig.~\ref{fig:geometry}a--c also use the \qty{488}{nm}
superlattice for phase imprinting, with the same orientation in all three.

Super- and subradiant tomography (Fig.~2a) uses a left-circularly polarized (LCP)
beam incident at $\approx$\ang{13} to one lattice beam, with a \qty{0.29}{G} bias
field oriented $\approx$\ang{37} from the nearest lattice beam
(Fig.~\ref{fig:geometry}a).
The superlattice runs along the lattice axis at $\approx$\ang{77} to this beam,
well above the \ang{38} threshold of Methods~\ref{subsec:phase imprinting},
so the kicked wavevector reaches $\approx 1.7k_\lambda$,
deep in the subradiant region of the Brillouin zone.
The same excitation beam drives the super-subradiance switching and
catch-and-release measurements (Figs.~2c and 3b), with the \qty{0.29}{G} field turned
to $\approx$\ang{40} from the nearest lattice beam (Fig.~\ref{fig:geometry}b). For lifetime and coherence measurements, the $T_1^0$, $T_1^\pi$, and $T_2^\pi$ measurements
(Fig.~\ref{fig:coherent_transfer}d,e) use a
$\qty{0.16}{G}$ bias field oriented at $\approx$\ang{16} from
the nearest lattice beam, so that the LCP light is almost purely $\sigma^-$ along the quantization axis (Fig.~\ref{fig:geometry}c). The $T_2^0$ dataset was acquired
with a slightly different bias-field configuration, with a \qty{0.20}{G} bias field and an orientation of
$\approx$\ang{24} from the nearest lattice beam. Photon collection (Figs.~\ref{fig:directionality} and \ref{fig:recycle}) keeps this \qty{0.16}{G} field
but uses a separate excitation beam, injected along the axis of the
in-vacuum asphere at $\approx$\ang{37} to the nearest lattice beam
and linearly polarized perpendicular to the array plane
(Fig.~\ref{fig:geometry}d).
For this beam, a $\pi/a$ kick along the superlattice axis lands near the
light-cone boundary, where the kicked mode is not protected from radiation, 
so we measure dark-state storage and single-mode collection with
separate excitation beams.
This separation is purely technical as the collection axis is fixed by the
position of the pre-installed asphere.
In an apparatus designed for this purpose, aligning the collection axis close
to a lattice beam, as for the storage beam, would allow storage, release and
single-mode collection with the same excitation beam.

\subsection{Theoretical model}
\label{subsec:theory}

We model the system as a collection of $N$ two-level emitters with ground state $|g_i\rangle$ and excited state $|e_i\rangle$, located at positions $\{\mathbf{r}_i=(x_i,y_i,0)\}$ that form a square array of lattice spacing $a$ in the
$xy$-plane. All emitters have the same resonance frequency $\omega_\lambda=2\pi c/\lambda$ and transition dipole moment pointing along the dipole axis $\mathbf{d}$. The lowering and raising operators of the $i$-th emitter are given by $\hat\sigma_i=|g_i\rangle\langle e_i|$ and $\hat\sigma_i^\dag=|e_i\rangle\langle g_i|$ respectively. The emitters couple to the common radiation field of the vacuum electromagnetic modes.
Tracing out the field within the Born-Markov approximation yields an effective master equation for the emitters' density matrix $\hat\rho$~\cite{lehmberg_radiation_1970,douglas_many-body_2026},
\begin{align}
\frac{d}{dt}\hat{\rho}=-\frac{i}{\hbar}\left[\hat{H},\hat{\rho}\right]
+\sum_{i,j=1}^N\Gamma_{ij}\left(\hat{\sigma}_j\hat\rho\hat\sigma_i^\dag-\tfrac12\{\hat\sigma_i^\dag\hat\sigma_j,\hat\rho\}\right).\label{eq:master}
\end{align}
The Lindbladian describes correlated spontaneous emission from the system.
The Hamiltonian $\hat{H}$ is given by
\begin{equation}
    \frac{\hat H}{\hbar}=-\sum_{i=1}^N\left[\delta_i(t)\hat\sigma_i^\dag\hat\sigma_i+\Omega_i(t)\hat\sigma_i^\dag+\Omega_i^*(t)\hat\sigma_i\right]+\sum_{i\ne j}J_{ij}\hat\sigma_i^\dag\hat\sigma_j,
\end{equation}
where $J_{ij}$ describes the coherent exchange of excitations between emitters $i$ and $j$ mediated by virtual photons. We additionally consider a plane-wave drive at frequency $\omega_L$ with Rabi frequency $\Omega_i(t)=\Omega(t)e^{i\mathbf{k}_L\cdot\mathbf{r}_i}$, as well as the emitter-dependent transition detuning $\delta_i=\omega_L-\omega_\lambda+\Delta_i$. 

The coherent $J_{ij}$ and dissipative $\Gamma_{ij}$ couplings are determined by the Green's tensor $\mathbf{G}\left(\mathbf{r},\omega\right)$ for a point dipole in vacuum~\cite{lehmberg_radiation_1970} and are given by 
\begin{equation}
J_{ij}-\frac{i}{2}\Gamma_{ij}
=-\frac{3}{2}\lambda \Gamma\mathbf{d}^{\dag}\!\cdot
\mathbf{G}(\mathbf{r}_i-\mathbf{r}_j,\omega_\lambda)\cdot\mathbf{d},
\label{eq:green-coupling}
\end{equation}
where $J_{ii}=0$ and $\Gamma_{ii}=\Gamma$ is the spontaneous decay rate of a single emitter. 
For an in-plane quantization axis $\hat{{B}}=(\cos\alpha,\sin\alpha,0)$, a circular dipole can be written as $\mathbf{d}=(-\sin\alpha,\cos\alpha,-i)/\sqrt{2}$, up to helicity and an overall phase.

\subsubsection{Weak-excitation (linear) regime}\label{subsubsec:linear}

If the excited state population of every atom remains small (i.e. $\langle \hat{\sigma}_i^\dag \hat{\sigma}_i\rangle \ll 1$ for all $i$), saturation of the two-level emitters can be neglected. Then, the expectation values of the atomic coherences $\beta_i = \langle \hat{\sigma}_i \rangle$ obey a closed set of linear differential equations
\begin{equation}
    \dot\beta_i(t)=i\delta_i(t)\beta_i(t)
    -i\sum_{j=1}^N
    \left(J_{ij}-\frac{i}{2}\Gamma_{ij}\right)
    \beta_j(t)+i\Omega_i(t),
    \label{eq:linear_eom}
\end{equation}
identical to those of a single excitation. In this linear regime, the total excited-state population is $P_{\mathrm{exc}}(t)=\sum_i\langle\hat\sigma_i^\dagger\hat\sigma_i\rangle\simeq\sum_i\abs{\beta_i(t)}^2$, and the total photon emission rate is $R(t)=\sum_{i,j}\Gamma_{ij}\langle\hat\sigma_i^\dagger\hat\sigma_j\rangle\simeq\sum_{i,j}\Gamma_{ij}\beta_i^*(t)\beta_j(t)$.

\subsubsection{Collective spin-wave modes of an infinite lattice}

Let us first consider the detuning to be equal for all atoms, $\delta_i \equiv \delta$. For an infinite lattice, translational symmetry then makes the eigenmodes of Eq.~(\ref{eq:linear_eom}) Bloch spin waves~\cite{asenjo-garcia_exponential_2017}. We define the spin-wave operators
\begin{equation}
    \hat s_{\mathbf k_\parallel}=N^{-1/2}\sum_j e^{-i\mathbf k_\parallel\cdot \boldsymbol\rho_j}\hat\sigma_j
\end{equation}
where $\mathbf k_\parallel$ is a two-dimensional quasi-momentum within the first Brillouin zone of the atomic lattice and $\boldsymbol\rho_j = (x_j,y_j)$ is the in-plane component of the emitter position $\mathbf r_j$. We denote the corresponding
single-excitation state by $|\mathbf k_\parallel\rangle=\hat s_{\mathbf k_\parallel}^\dagger|G\rangle$, with $|G\rangle=\bigotimes_j|g_j\rangle$. In the linear regime, the amplitude $v_{\mathbf k_\parallel}=\langle\hat s_{\mathbf k_\parallel}\rangle$ in each mode evolves independently, 
\begin{equation}
\dot v_{\mathbf k_\parallel}=i(\delta - J_{\mathbf k_\parallel}+i\Gamma_{\mathbf k_\parallel}/2)v_{\mathbf k_\parallel} + i\Omega_\mathbf{k_\parallel},
\end{equation}
where the momentum-space cooperative shifts $J_{\mathbf{k}_\parallel}$ and decay rates $\Gamma_{\mathbf{k}_\parallel}$ are given by the Fourier transform of the Green's function, $\tilde{\mathbf{G}}\left(\mathbf{k}_\parallel\right) = \sum_j e^{-i\mathbf{k}_\parallel\cdot\boldsymbol\rho_j} \mathbf{G}(\boldsymbol\rho_j)$. For a plane-wave drive, $\Omega_{\mathbf k_\parallel}=N^{-1/2}\sum_j e^{-i\mathbf k_\parallel\cdot\boldsymbol\rho_j}\Omega_j = \sqrt{N} \Omega \delta_{\mathbf k_\parallel,\mathbf k_L^{\parallel}}$, the laser addresses only the spin wave whose momentum matches the in-plane projection of $\mathbf k_L$, modulo reciprocal lattice vectors.

Because in-plane momentum is conserved, a spin wave with momentum $\mathbf k_\parallel$ can only emit photons with out-of-plane wavevector $k_\perp=\pm\sqrt{k_{\lambda}^2-|\mathbf k_\parallel|^2}$, where $k_\lambda=2\pi/\lambda$. This defines the light cone, $|\mathbf k_\parallel|\le k_\lambda$: the region of momentum space where $k_\perp$ is real and emission into propagating photons is possible. Modes inside the light cone can radiate into free space and are referred to as bright. In contrast, modes outside it couple only to evanescent
fields and do not decay ($\Gamma_{\mathbf k_\parallel}=0$). We therefore call these modes dark or subradiant. By reciprocity, dark modes cannot be excited by propagating fields
either, which makes their preparation challenging.

\subsubsection{Selective coupling between spin-wave modes}

A periodic spatial detuning profile couples different spin-wave modes~\cite{rubies-bigorda_photon_2022}. Expanding a general detuning profile
as
\begin{equation}\label{eq:detuningfourier}
    \Delta_j = \sum\limits_{\mathbf{Q}} \Delta_\mathbf{Q} e^{i\mathbf{Q}\cdot\boldsymbol\rho_j},
\end{equation}
with $\mathbf Q$ in the first Brillouin zone, the equations of motion in the
absence of drive read
\begin{equation}
    \frac{dv_{\mathbf{k}_\parallel}}{dt} = -i\left(
    J_{\mathbf{k}_\parallel} - \frac{i\Gamma_{\mathbf{k}_\parallel}}{2}
    \right)v_{\mathbf{k}_\parallel} 
    + i
    \sum\limits_{\mathbf{Q}} 
    \Delta_\mathbf{Q}
    v_{\mathbf{k}_\parallel-\mathbf{Q}}.
\end{equation}
Each Fourier component $\Delta_\mathbf{Q}$ couples spin waves with momenta
$\mathbf{k}_\parallel$ and $\mathbf{k}_\parallel-\mathbf{Q}$. Thus, sets of momentum states can be selectively coupled by controlling the periodicity and amplitude of the detuning pattern.

\subsubsection{Subradiant state preparation via phase imprinting}\label{subsubsec:twomode}

We prepare a subradiant state in two steps. First, a laser pulse with in-plane momentum $\mathbf k_0$ excites the bright spin wave $|\mathbf k_0\rangle$. Second, a one-dimensional optical superlattice of period $2a$ along the $\hat{x}$ direction applies the periodic detuning pattern
\begin{equation}\label{eq:imprint_detuning}
\Delta_j
=\Delta_{\rm imp}
\cos^2\!\left(\frac{\pi x_j}{2a}\right)
=\frac{\Delta_{\rm imp}
}{2}
\left[1+\cos\left(\frac{\pi x_j}{a}\right)\right],
\end{equation}
such that alternating rows experience detunings of $\Delta_{\mathrm{imp}}$ and zero, respectively. This detuning pattern couples the mode $|\mathbf k_0\rangle$ exclusively to $|\mathbf k_\pi\rangle$, with $\mathbf k_\pi=\mathbf k_0+(\pi/a,0)$. The in-plane momentum $\mathbf{k}_0$ of the laser pulse is chosen such that $|\mathbf k_\pi\rangle$ lies outside the light cone and is dark (Methods~\ref{subsec:phase imprinting}).

During the imprint pulse, the amplitudes of both modes in the frame rotating at $\Delta_{\rm imp}/2$ read
\begin{equation}
\frac{d}{dt}\begin{pmatrix}v_{\mathbf k_0}\\ v_{\mathbf k_\pi}\end{pmatrix}
=\begin{pmatrix}
-iJ_{\mathbf k_0}-\Gamma_{\mathbf k_0}/2 & i\Delta_{\rm imp}/2\\
i\Delta_{\rm imp}/2 & -iJ_{\mathbf k_\pi}-\Gamma_{\mathbf k_\pi}/2
\end{pmatrix}
\begin{pmatrix}v_{\mathbf k_0}\\ v_{\mathbf k_\pi}\end{pmatrix}.
\end{equation}
The excitation thus undergoes damped Rabi oscillations between the two modes.
For $|J_{\mathbf k_0}-J_{\mathbf k_\pi}|\ll\Delta_{\rm imp}$, these oscillations are near-resonant,
have Rabi frequency
$\Omega_{\rm eff}=\sqrt{(\Delta_{\rm imp}/2)^2-(\Gamma_{\mathbf k_0}-\Gamma_{\mathbf k_\pi})^2/16}$
and are damped at the average decay rate of both modes,
$(\Gamma_{\mathbf k_0}+\Gamma_{\mathbf k_\pi})/2\simeq\Gamma_{\mathbf k_0}/2$.
Transfer to the dark mode is maximal at
$t_\pi\simeq\pi/(2\Omega_{\rm eff})\simeq\pi/\Delta_{\rm imp}$, and is lossless
only if $\Gamma_{\mathbf k_0}t_\pi\ll1$.

\begin{figure}
    \centering
    \includegraphics[width=\linewidth]{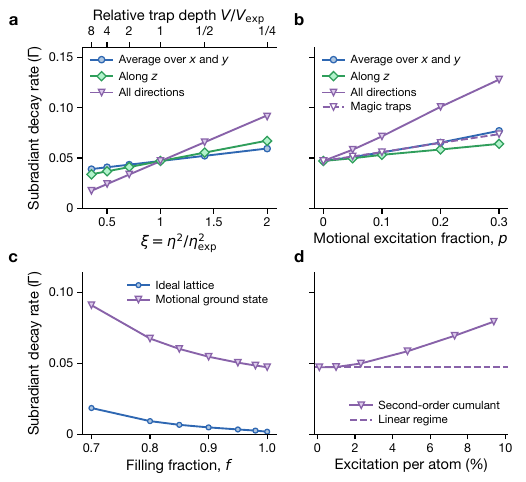}
    \caption{Simulated decay rate $1/T_1$, in units of $\Gamma$, striped state in a square lattice of $1976$ sites with a circular boundary. (a) Decay rate versus the relative squared Lamb-Dicke parameter $\xi=\eta^2/\eta^2_{\mathrm{exp}}$ (lower axis) or, equivalently, the relative trap depth $V/V_{\mathrm{exp}}$ (upper axis), at unit filling with all atoms in the motional ground state. The depth is varied for the $x$ or the $y$ directions alone (and the results are then averaged), for the $z$ direction alone, or for all three lattices together. Lines are linear fits. (b) Decay rate versus the probability $p$ of occupying the first motional excited state, at unit filling and the experimental trap depths, for excitations along $x$ or $y$ (averaged), along $z$, and along all three axes. Solid lines include the differential light shifts, while simulations for the dashed line set them to zero (magic traps). Each point is averaged over $50$ random configurations of the motional states. (c) Decay rate versus filling fraction $f$, for an ideal lattice with the atoms frozen at the site centers and for atoms in the motional ground state of the experimental traps. Each point is averaged over $50$ random vacancy patterns.
    (d) Decay rate versus excitation per atom, simulated with the second-order cumulant model for atoms in the motional ground state of the experimental traps at unit filling. The dashed line shows the linear model of Methods~\ref{subsubsec:linear}.}\label{fig:theorysims}
\end{figure}

\subsection{Modeling the experimental array}
\label{subsec:modeling}

The ideal model of Methods~\ref{subsec:theory} assumes an infinite, perfectly filled lattice of pinned atoms. In practice, the finite lattice size means the prepared excitation is a wavepacket of momenta centered on the in-plane projection of the driving-laser wavevector, rather than a single Bloch mode. Coherent and dissipative dipole-dipole interactions also act during the finite-duration imprint pulse and modify the transfer, and experimental imperfections such as vacancies and atomic motion need to be taken into account. Here, we include these effects to simulate the phase-imprint dynamics of Fig.~\ref{fig:coherent_transfer}(c) and to identify what limits the subradiant lifetime. Unless otherwise stated, we use the linear model of Methods~\ref{subsubsec:linear}.

\subsubsection{Experimental imperfections}

\emph{Imperfect lattice filling.} Vacancies in the lattice can break translation symmetry, coupling subradiant states to radiating ones. Each site of the array is occupied independently with probability $f$.

\emph{Atomic motion.} We treat motion in the traps in the harmonic approximation, with oscillator length $\ell_a = (\lambda_L/2\pi)(V_a/E_r)^{-1/4}$ along each axis $a\in\{x,y,z\}$. Assuming the atomic motion is fast compared to the spin dynamics, we average the dipole-dipole coherent $J_{ij}$ and dissipative $\Gamma_{ij}$ interactions over the motional wavefunction of each atom. Along each axis, an atom occupies the motional ground state with probability $1-p_a$ and the first excited state with probability $p_a$.

Because the trapping lattices are not magic, the ground and excited electronic states have different polarizabilities, $\alpha_e\neq\alpha_g$. The lattice along axis $a\in\{x,y,z\}$ therefore shifts the transition frequency by $\delta_a(r_a)=A_a\sin^2(k_a r_a)$, where $r_a$ is the displacement from the trap center along $a$, $A_a=(\alpha_e/\alpha_g-1)V_a$, and the lattice wavevectors are $k_x=k_y=\pi/a$ and $k_z=2\pi/(1030\,\text{nm})$. For fast atomic motion, each atom experiences this shift averaged over its motional wavefunction, so that atoms in different motional states acquire a differential light shift. Relative to an atom in the motional ground state along all axes, atom $j$ is detuned by
\begin{equation}\label{eq:difflightshift}
    \delta_j=\sum_{a=x,y,z}A_a
    \left[
    \langle n_{ja}|\sin^2(k_a x)|n_{ja}\rangle
    -
    \langle 0|\sin^2(k_a x)|0\rangle
    \right],
\end{equation}
where $n_{ja}\in\{0,1\}$ is its motional state along axis $a$.

\subsubsection{Phase-imprint dynamics}

To model the phase-imprint dynamics shown in Fig.~\ref{fig:coherent_transfer}, we simulate the experimental sequence on the sites of the experimental atom mask (816 sites on a $37\times44$ grid). In each simulated shot, sites are filled with probability $f=760/816$, matching the measured mean atom number, and atoms are motionally excited with probabilities $p_y=1.8\times10^{-3}$ and $p_x=p_z=3\times10^{-4}$. 

Each shot then follows the experimental sequence. A $0.3~\mu\text{s}$ resonant pulse with phase $u_{ij}=e^{i\mathbf{k}_L\cdot\mathbf{r}_{ij}}$ on every filled site first excites the bright mode. The superlattice is then held on for a time $t\in[0,15]\,\mu\text{s}$, shifting alternate rows by $\Delta_{\rm imp}$. This detuning pattern drives the two-mode dynamics of Methods~\ref{subsubsec:twomode}, fully transferring the excitation after $t_\pi=\pi/\Delta_{\rm imp}=3.5\,\mu\text{s}$ ($\Delta_{\rm imp}/2\pi=143\,\text{kHz}$). In the finite, imperfect lattice, the oscillations occur between bright modes centered at $\mathbf{k}_0$ and dark modes centered at $\mathbf{k}_\pi$, rather than between single Bloch modes.

After each superlattice time, we compute the amplitude in the frame of the drive, $F_{ij}=\beta_{ij}e^{-i\mathbf{k}_L\cdot\mathbf{r}_{ij}}$, on the image grid. We take $F_{ij}=0$ on empty sites and average over 100 shots. We then apply the same analysis as for the measured data: we sum the two-dimensional power spectrum over a 31-pixel window around $\mathbf{k}_\parallel=0$ to obtain $P_0$, and over the window shifted by half the grid along $x$ to obtain $P_\pi$. We plot $P_{0,\pi}/(P_0+P_\pi)$ and $P_0+P_\pi$, normalized to its maximum. Since the simulation has no detection noise, no background is subtracted.

\subsubsection{Limits on the subradiant lifetime}

For an infinite lattice of pinned emitters, momentum states outside the light cone are perfectly dark, $\Gamma_{\mathbf k_\parallel}=0$. In a finite lattice, however, these states acquire a nonzero decay rate, which is further increased due to missing atoms, atomic motion within the traps, and finite spin excitation fraction. We study each of these effects separately in a square lattice of 1976 sites with a circular boundary, with the quantization axis at $15^\circ$ to $\hat y$. Rather than using the phase imprint, we prepare the subradiant state directly on a fully filled lattice with a resonant pulse with phase profile $e^{i\mathbf k_L\cdot\mathbf r_j}(-1)^{j_x}$, where $j_x$ denotes the integer lattice-site index along the $\hat x$ direction. The alternating sign $(-1)^{j_x}$ between neighboring rows mimics the phase imprinting of Methods~\ref{subsec:phase imprinting}.

We extract the subradiant lifetime by fitting the excited-state population $P_{\mathrm{exc}}(t)$ to $A e^{-t/T_1}$, with $A$ and $T_1$ as free parameters. Since the decay is not strictly exponential, the fitted $T_1$ depends on the fitting window. To ensure consistency across simulations, we fit over approximately the same fractional decay, down to about one third, of the initial population. Unless the parameter is being varied, we use unit filling $f=1$, no motional excitation $p_a=0$, and the experimental trap depths.

\emph{Trap depth.} 
To isolate the effect of zero-point motion, we scale the lattice depths as $V_a=sV_{a,\mathrm{exp}}$, with $s\in\{1/4,1/2,1,2,4,8\}$. 
For harmonic traps, the oscillator length then scales as $\ell_a\propto V_a^{-1/4}$, and the squared Lamb--Dicke parameter as $\eta_a^2=(k_\lambda\ell_a)^2 \propto s^{-1/2}$. We scale either a single in-plane lattice ($x$ or $y$, with similar lifetimes that we average), the $z$ lattice alone, or all three lattices together (keeping the experimental ratio of their depths constant). As shown in Fig.~\ref{fig:theorysims}(a), the decay rate increases linearly with the squared Lamb--Dicke parameter, $\xi=\eta^2/\eta^2_{\mathrm{exp}}=(V/V_{\mathrm{exp}})^{-1/2}$, consistent with previous theoretical studies of atomic motion in subwavelength arrays~\cite{guimond_subradiant_2019,eltohfa_effects_2025}.

\emph{Motional excitations.} We vary the probability $p$ of occupying the first motional excited state along $x$ or $y$ (averaged), along $z$, or independently along all three axes [Fig.~\ref{fig:theorysims}(b)]. A motionally excited atom affects the dynamics in two ways: its wider position distribution modifies the averaged coherent $J_{ij}$ and dissipative $\Gamma_{ij}$ interactions, and it acquires the differential light shift of Eq.~\eqref{eq:difflightshift}. For each $p$, we average $P_{\mathrm{exc}}(t)$ over 50 random configurations of the motional states before fitting. With excitations along all axes, $p=0.2$ roughly doubles the subradiant decay rate. Repeating the simulation without differential light shifts, which corresponds to magic trapping, isolates the contribution of the broadened position distribution, which accounts for about a third of the increase.

\emph{Vacancies.} 
In Fig.~\ref{fig:theorysims}(c), we vary the filling fraction $f\in[0.7,1]$, both for an ideal lattice with the atoms frozen at the site centers and for atoms in the motional ground state of the experimental traps. For each $f$, we average $P_{\mathrm{exc}}(t)$ over 50 random vacancy patterns before fitting the subradiant decay rate. For atoms in the experimental traps, $30\%$ vacancies roughly double the subradiant decay rate.

\emph{Excitation density.} The linear model of Methods~\ref{subsubsec:linear} neglects the saturation of the two-level atoms and is therefore accurate only at low excitation densities. To capture higher densities, we simulate the dynamics with a second-order cumulant expansion~\cite{rubies-bigorda_characterizing_2023,ostermann_breakdown_2024}. For atoms in the motional ground state of the experimental traps at unit filling, we vary the excitation fraction between $0.1\%$ and $10\%$ by tuning the Rabi frequency of the $0.3\,\mu\text{s}$ drive. At low excitation fractions, the cumulant model reproduces the density-independent lifetime of the linear model. At higher fractions, the subradiant decay rate grows, increasing by $\sim70\%$ at $9.4\%$ excitation [Fig.~\ref{fig:theorysims}(d)]. This increase arises because an atom cannot be excited twice. This nonlinearity makes the spin-wave excitations interact, scattering them out of the subradiant modes into other momentum modes, including rapidly decaying bright modes inside the light cone~\cite{wang_universal_2026}. Since the scattering requires two excitations to approach the same site, it grows with excitation density.

\bibliography{SR_references}

\end{document}